\documentclass{article}

\usepackage{microtype}
\usepackage{graphicx}
\usepackage{subcaption}
\usepackage{booktabs}
\usepackage{hyperref}

\usepackage[preprint]{icml2027}

\usepackage{amsmath}
\usepackage{amssymb}
\usepackage{mathtools}
\usepackage{amsthm}
\usepackage{multirow}
\usepackage{float}
\usepackage[capitalize,noabbrev]{cleveref}

\theoremstyle{plain}
\newtheorem{theorem}{Theorem}[section]
\newtheorem{proposition}[theorem]{Proposition}
\newtheorem{lemma}[theorem]{Lemma}

\theoremstyle{definition}

\theoremstyle{remark}
\newtheorem{remark}[theorem]{Remark}

\newcommand{\VoI}{\mathrm{VoI}}
\newcommand{\PoU}{\mathrm{PoU}}
\newcommand{\eps}{\varepsilon}
\newcommand{\E}{\mathbb{E}}
\newcommand{\R}{\mathbb{R}}
\newcommand{\cost}{\mathrm{cost}}
\newcommand{\UniPriv}{\textsc{UniPriv}}
\newcommand{\kRR}{$k$-RR}
\DeclareMathOperator*{\argmax}{arg\,max}

\icmltitlerunning{The Price of Universality in Private State Release}

\begin{document}

\twocolumn[
  \icmltitle{Releasing One Private State\\ to Decision-Makers with Unknown Utilities}

  \icmlsetsymbol{equal}{*}
  \begin{icmlauthorlist}
    \icmlauthor{Zhiyuan Zhang}{ucla}
  \end{icmlauthorlist}
  \icmlaffiliation{ucla}{University of California, Los Angeles, USA}
  \icmlcorrespondingauthor{Zhiyuan Zhang}{hollyzhang03@ucla.edu}
  \icmlkeywords{differential privacy, value of information, information design, games}
  \vskip 0.3in
]

\printAffiliationsAndNotice{}

\begin{abstract}
A holder of a private state must broadcast one differentially private signal to several receivers whose decision problems it does not know. We define the \emph{price of universality}, the worst-case loss in value of information of the best universal $\eps$-LDP release relative to releases tailored to each receiver, and show that it is the value of a linear programme over $2^K$ staircase pattern weights. The optimal competitive ratio is exactly $1/(2^{K-1}-1)$ over all tasks and $1/(K-1)$ over ordered two-action tasks, attained by a random bipartition and a random threshold, two mechanisms with no parameters. Inside games, we isolate exactly the part of an observer's inference that is due to the release, and we bound any receiver's gain from it by $\Delta\tanh(\eps/2)(1-\sum_s\pi(s)^2)$. Pre-registered experiments on poker, dice, a wargame class and a fog-of-war game show that solving the LP raises the worst receiver's competitive ratio by $0.2$--$0.4$ on the receivers it was solved for. On new receivers it beats the parameter-free mechanisms only when solved on the whole rule class, and then only on non-transitive classes at small budgets; against a zero-sum eavesdropper every deployable release is net-negative.
\end{abstract}

\section{Introduction}
\label{sec:intro}

Consider a player in a hidden-information game who holds a private state $s$, such as the identity of a unit, the rank of a card or the type of a piece. The player wants to tell several teammates about $s$ with a single broadcast $Z$. Each teammate faces a decision that depends on $s$ and on information the player cannot see, such as the teammate's own cards, and an eavesdropper hears the same broadcast. The player is willing to leak at most $\eps$ nats about $s$, in the sense of local differential privacy (LDP).

If the holder knew a receiver's utility $u(s,a)$, the $\eps$-LDP channel that maximises that receiver's value of information would be the solution of a linear programme, because extremal LDP channels have staircase columns \citep{kairouz2016extremal}. Without $u$, the holder must choose one channel for a whole class of receivers. We call the resulting loss the \emph{price of universality}: one minus the best achievable worst-case ratio between the value a universal channel gives a receiver and the value of a channel tailored to that receiver. The problem is a privacy-constrained form of robust information design, in which a sender commits to one signal without knowing the receiver's preferences or beliefs \citep{dworczak2022robust,kosterina2022persuasion,hu2021robust}, but with the receiver's own value as the objective (\cref{sec:related}).

This paper answers three questions. The first is how large the price of universality is. It can be computed exactly by an LP, and its worst case has a closed form: the optimal competitive ratio is $1/(2^{K-1}-1)$ over all tasks and $1/(K-1)$ over ordered two-action tasks, and both constants are attained by mechanisms with nothing to fit, a random bipartition and a random threshold. The second is what a release costs inside a game, where the rules and the players' strategies already reveal the secret. We separate exactly the part of an observer's inference that the release is responsible for, and we bound what any receiver can gain from it. The third question matters most in practice: is solving the LP for a given population of receivers worth it, compared with the parameter-free mechanisms the theory already supplies? Our pre-registered experiments give a mostly negative answer. The LP's advantage on the receivers it was solved for largely disappears on new receivers, and it remains only when the LP is solved on the whole rule class and the receivers' needs are non-transitive.

\paragraph{Contributions.} The staircase structure, the LP for a known utility and the optimality of binary randomised response at $K=2$ are due to \citet{kairouz2016extremal}; the results below are new. In \cref{sec:theory} we formulate the price of universality as an LP, prove the exact constants $1/(2^{K-1}-1)$ and $1/(K-1)$, and derive from LP duality a computable certificate and explicit lower bounds that depend on how many distinct staircase patterns the receivers need and how exclusively each needs its own. Because a ratio-optimal channel can lose much value in absolute terms at large $\eps$, we also bound the additive price in closed form; an order on the secrets keeps it below $\frac{K-2}{K-1}\cdot\tfrac12\tanh(\eps/2)$, whereas without an order it approaches its maximum as $K$ grows. In \cref{sec:games} we prove an exact decomposition of an observer's posterior into prior, rule, strategy and release terms, and a bound of $\Delta_u\tanh(\eps/2)(1-\sum_s\pi(s)^2)$ on any receiver's gain that is tight for binary uniform secrets and extends to adaptive multi-round releases and evolving secrets. In \cref{sec:experiments} we report pre-registered experiments on exact poker and dice games, a hidden-unit wargame class and a 256-state fog-of-war game, negative results included: the LP's in-sample advantage of $0.22$ in worst-receiver ratio over the average-case LP at $\eps\le2$ does not survive new receivers, a budget schedule for evolving secrets helps mainly at large budgets, and against a zero-sum eavesdropper every deployable release has negative net value.

\section{Problem Setup}
\label{sec:setting}

\paragraph{Threat model.} A holder $O$ knows a private state $s\in[K]=\{0,\dots,K-1\}$ and the public history $h$. It runs a public mechanism $M$ and broadcasts $Z=M(s;h)$. Each receiver $R_j$ knows $h$, $Z$ and its own private type $c_j$, and maximises a utility $u_{c_j}(s,a)$. The holder does not know $c_j$, so the utility is unknown because the receiver holds private information, not by assumption. An eavesdropper $E$ knows $h$, $Z$, $M$ and the prior, and either infers $s$ or best-responds to $O$. We use two adjacency relations. Under \texttt{full} adjacency, which all one-shot results use, any two states compatible with $h$ are adjacent. Under \texttt{path} adjacency, two whole trajectories $s_{1:T}$ of an evolving secret are adjacent, and budgets add across rounds. The budget grid is $\eps\in\{0.25,\dots,8\}$, and every mechanism is pure $\eps$-LDP.

\paragraph{Value of information.} A \emph{task} is a prior $\pi\in\Delta_K$ and a finite decision problem $u:[K]\times A\to\R$. For a channel $Q(z\mid s)$,
\begin{equation}
\VoI_u(Q)=\E_Z\big[\max_a\E[u(s,a)\mid Z]\big]-\max_a\E[u(s,a)]\ \ge0 .
\label{eq:voi}
\end{equation}
$Q$ is $\eps$-LDP iff $Q(z\mid s)\le e^{\eps}Q(z\mid s')$ for all $z,s,s'$; $\VoI^*_u(\eps)$ is the supremum of \eqref{eq:voi} over $\eps$-LDP channels, and $u$ is \emph{effective} at $\eps$ iff $\VoI^*_u(\eps)>0$. For a finite set $U$ of effective tasks, the \emph{competitive ratio} of a channel, the best universal ratio, and the price of universality are
\begin{align*}
\rho_U(Q)&=\min_{u\in U}\frac{\VoI_u(Q)}{\VoI^*_u(\eps)},\\
\rho^*(U)&=\max_Q\rho_U(Q),
\qquad
\PoU(U)=1-\rho^*(U).
\end{align*}
We measure the price as a ratio because at small $\eps$ roughly half of random tasks have $\VoI^*_u(\eps)=0$ for \emph{every} channel, and these tasks would dominate an additive worst case. The ratio asks how much of the achievable value a universal channel delivers. We also report how much is lost in absolute terms, through the \emph{additive gap} $(\VoI^*_u-\VoI_u(Q))/\Delta_u$, where $\Delta_u=\max_s(\max_au(s,a)-\min_au(s,a))$ is the task's payoff range, together with the \emph{retention} $\VoI_u(Q)/\VoI_u(\text{no privacy})$ and the fraction of effective tasks.

\paragraph{Notation.} Write $E=e^{\eps}$. For $S\subseteq[K]$ the \emph{pattern} $p_S\in\R^K$ equals $E$ on $S$ and $1$ off $S$. Fix a prior-optimal default action $a_0$ and define gains $g_a(s)=u(s,a)-u(s,a_0)$ and $h_a=\pi\odot g_a$, so that $\sum_sh_a(s)\le0$. Three derived quantities are used throughout:
\begin{align*}
\cost(S)&=\textstyle\sum_sp_S(s)=|S|E+K-|S|,\\
\VoI_u(Q)&=\textstyle\sum_z\max_a\langle Q(z\mid\cdot),h_a\rangle,\\
v_u(S)&=\max_a\langle p_S,h_a\rangle\ \ge0,
\end{align*}
where $v_u(S)$ is the value of pattern $S$ for task $u$.

\section{How Large Is the Price of Universality?}
\label{sec:theory}

All proofs are in \cref{app:proofs}, and the released code checks every statement numerically on random and constructed instances.

\paragraph{Staircase LP.} \citet{kairouz2016extremal} showed that every column of an $\eps$-LDP channel is a conic combination of patterns $p_S$, and that splitting a column never lowers \eqref{eq:voi}. The per-task optimum and the best universal ratio are therefore the pair of LPs
\begin{gather}
\VoI^*_u(\eps)=\max\Big\{\sum_S\theta_Sv_u(S):\ \theta\ge0,\ \sum_S\theta_Sp_S=\mathbf 1\Big\},
\label{eq:lp}\\
\rho^*(U)=\max\Big\{t:\ \sum_S\theta_Sv_u(S)\ge t\,\VoI^*_u\ \ \forall u\in U\Big\}
\notag
\end{gather}
over the same feasible set. We call the second \UniPriv-ratio; \UniPriv-add instead minimises the worst additive gap. Both are exact and have $2^K$ variables (\cref{sec:mechanisms} discusses the cost). The results below rest on two properties of the feasible set.

\begin{lemma}[feasible pattern weights]
\label{lem:feasible}
$\theta\ge0$ is feasible in \eqref{eq:lp} iff the inclusion rate $\rho_s=\sum_{S\ni s}\theta_S$ is the same for every $s$ and $\sum_S\theta_S=1-(E-1)\rho$. Consequently $\sum_S\theta_S\cost(S)=K$, and every nonempty proper $S$ has $\theta_S\le1/(1+E)$.
\end{lemma}

\begin{theorem}[all tasks]
\label{thm:all}
Let $M_{\rm rp}$ put weight $1/((2^{K-1}-1)(1+E))$ on every nonempty proper subset (a uniformly random bipartition followed by binary randomised response). For every task with finitely many actions, $\VoI_u(M_{\rm rp})\ge\VoI^*_u(\eps)/(2^{K-1}-1)$. For every $K$ and $\eps$ there is a set of $2^K-2$ effective two-action tasks with $\rho^*(U)=1/(2^{K-1}-1)$. For $K=2$ the unique bipartition gives $\rho^*=1$, the binary optimality of randomised response of \citet{kairouz2016extremal} in our terms.
\end{theorem}

\begin{theorem}[ordered two-action tasks]
\label{thm:ordered}
Let $\mathcal O^2_K$ be the two-action tasks whose gain $g$ changes sign at most once along $0<1<\dots<K-1$. The random threshold mechanism $M_{\rm thr}$ (weight $1/((K-1)(1+E))$ on each of the $2(K-1)$ threshold patterns $[j,K)$, $[0,j)$) satisfies $\VoI_u(M_{\rm thr})\ge\VoI^*_u(\eps)/(K-1)$ on $\mathcal O^2_K$, and $1/(K-1)$ is attained.
\end{theorem}

\Cref{thm:ordered} covers two actions only. Whether the same guarantee holds for every task whose gains $g_a$ are all single-crossing is open (\cref{rem:multi}); it holds in every E1 cell with three-action receivers, and the constant cannot be improved.

The constants count the bipartitions a class can require: $2^{K-1}-1$ in general and $K-1$ for thresholds. The hardest instances consist of tasks that each benefit from a single pattern only, so a universal channel must spread its inclusion budget evenly over all of them. \Cref{thm:pou} turns this observation into a bound for any task set.

\begin{theorem}[heterogeneity lower bounds on the price]
\label{thm:pou}
Let $r_u(S)=v_u(S)/\VoI^*_u(\eps)$ and $\tilde r_u=r_u/(1+E)\in[0,1]$, the fraction of task $u$'s optimal value served by the single pattern $S$. (i) \emph{Duality:}
\begin{align*}
\rho^*(U)=\min\ &\textstyle\sum_sy_s\\
\text{s.t.}\ &\lambda\in\Delta_U,\ \ \langle y,p_S\rangle\ge\textstyle\sum_u\lambda_ur_u(S)\ \ \forall S.
\end{align*}
(ii) \emph{Explicit certificate:} for every $\lambda\in\Delta_U$, $\rho^*(U)\le\gamma_K(\eps)\,\Omega_\lambda(U)$ with $\gamma_K(\eps)=K(1+E)/(E+K-1)$ and $\Omega_\lambda(U)=\max_S\sum_u\lambda_u\tilde r_u(S)$. (iii) \emph{Near-exclusive families:} if $u_1,\dots,u_N\in U$ have distinct patterns $S_1,\dots,S_N$ with $\tilde r_{u_i}(S)\le\eta$ for all $S\ne S_i$, then
\[
\PoU(U)\ \ge\ 1-\tfrac{K(1+E)}{\sum_i\cost(S_i)}-\eta\gamma_K(\eps)\ \ge\ 1-\gamma_K(\eps)\big(\tfrac1N+\eta\big),
\]
with equality in the first bound for exclusive symmetric families, which recovers \cref{thm:all,thm:ordered}.
\end{theorem}

Part (i) is the programme the released code solves to certify a price, and parts (ii) and (iii) are its explicit consequences. The price grows with the number of distinct patterns the receivers need ($N$) and with how exclusively they need them (small $\eta$). On our wargame task sets the explicit certificate is informative for non-transitive classes at $\eps\le2$ ($\PoU\ge0.29$--$0.46$ certified against a true $0.70$--$0.74$ at $K=8$) and vacuous at $\eps=4$, while the dual LP is tight everywhere (\cref{app:checks}).

\paragraph{Additive price.} Let $\mathcal U_2(K)$ be the two-action tasks with gains in $[-1,1]$ and any prior, $\mathcal O_2(K)$ its single-crossing subclass, and $A(\mathcal C,\eps)=\inf_Q\sup_{u\in\mathcal C}[\VoI^*_u(\eps)-\VoI_u(Q)]$. No task in $\mathcal U_2$ has value above $\tfrac12\tanh(\eps/2)$, and a \emph{pair task} (uniform prior on two states, gains $\pm1$) attains it.

\begin{theorem}[additive price]
\label{thm:additive}
Let $f_K(\eps)=\max_{1\le j\le K-1}j(K-j)/(jE+K-j)$. Then $A(\mathcal O_2(K),\eps)\le A(\mathcal U_2(K),\eps)$, and the two lower and two upper bounds are
\begin{align*}
A(\mathcal O_2(K),\eps)&\ \ge\ \tfrac12\tanh\tfrac\eps2-\tfrac{(E-1)f_K(\eps)}{2(K-1)},\\
A(\mathcal U_2(K),\eps)&\ \ge\ \tfrac12\tanh\tfrac\eps2-\frac{(E-1)K}{2(E+K-1)\sqrt{K-1}}\\
&\hphantom{\ \ge\ \tfrac12\tanh\tfrac\eps2}-\frac{\mathbf 1[K\text{ odd}]}{2K},\\
A(\mathcal O_2(K),\eps)&\ \le\ \min\Big\{\tfrac{K-2}{K-1}\cdot\tfrac12\tanh\tfrac\eps2,\ \tfrac{K-1}{E+K-1}\Big\},\\
A(\mathcal U_2(K),\eps)&\ \le\ \min\Big\{\big(1-\tfrac1{2^{K-1}-1}\big)\tfrac12\tanh\tfrac\eps2,\ \tfrac{K-1}{E+K-1}\Big\}.
\end{align*}
The first lower bound is exactly the minimax value over all pair tasks, and $\frac{K-2}{K-1}\cdot\tfrac12\tanh\frac\eps2$ is the exact worst case of $M_{\rm thr}$.
\end{theorem}

In particular $A=0$ for $K=2$. For ordered tasks the lower and upper bounds are $\frac{\eps}{8}\frac{K-2}{K-1}$ and $\frac{\eps}{4}\frac{K-2}{K-1}$ at small $\eps$, a factor of $2$ apart; at large $\eps$ they differ by at most a factor of $4$ and vanish like $Ke^{-\eps}$, where \kRR\ is near-optimal. Over \emph{all} two-action tasks, in contrast, the price tends to its maximum $\tfrac12\tanh(\eps/2)$ as $K\to\infty$ at fixed $\eps$. The $\sqrt K$ bound behind this limit is informative only for $K\gg e^{2\eps}$ (positive from $K=16$ at $\eps=1$, but only beyond $K\approx3{,}000$ at $\eps=4$), so it establishes the limit but says nothing about our $K\le12$ regime. An order on the secrets is therefore what makes additive universality possible. Since ratio-optimal channels are not additively optimal, we solve for and report both criteria.

The theory thus already supplies two mechanisms with worst-case guarantees and no parameters, $M_{\rm rp}$ for arbitrary tasks and $M_{\rm thr}$ for ordered ones. Solving the LP for a specific set of receivers can only do better, and \cref{sec:experiments} asks by how much, and whether the gain survives receivers the LP has not seen.

\section{What Does a Release Cost Inside a Game?}
\label{sec:games}

In a game the rules themselves reveal the secret, through a public card or a forced reveal, and so do equilibrium strategies. The statement that the transcript is $\eps$-DP is then false for reasons that have nothing to do with the release, and privacy has to be accounted for history by history.

\begin{proposition}[double ledger]
\label{prop:ledger}
Consider an extensive-form game with public history $h=(e_1,\dots,e_n)$ whose events are rule events with law $P_{\rm R}(e_i\mid s,c,h_{<i})$, holder actions $\sigma_O(e_i\mid s,h_{<i})$, opponent actions $\sigma_E(e_i\mid c,h_{<i})$ and releases $Q_i(e_i\mid s,h_{<i})$ that are $\eps_i(h_{<i})$-LDP in $s$ for each $h_{<i}$. For an observer of type $c$ and any two holder types $s,s'$ consistent with $h$,
\[
\log\tfrac{P(s\mid h,c)}{P(s'\mid h,c)}=\log\tfrac{\pi(s\mid c)}{\pi(s'\mid c)}+\mathrm{Rule}+\mathrm{Strategy}+\mathrm{Release},
\]
where each account is the sum of the log-likelihood ratios of its events, the opponent's own actions cancel, and the release account lies in $[-\sum_i\eps_i,\sum_i\eps_i]$ on \emph{every} history. The rule and strategy accounts are unbounded (and $\pm\infty$ under pure strategies).
\end{proposition}

\begin{theorem}[gain bound]
\label{thm:gain}
For every task, prior and $\eps$-LDP channel, writing $Q_s=Q(\cdot\mid s)$,
\begin{align*}
\VoI_u(Q)&\le\textstyle\sum_{s<s'}\pi(s)\pi(s')\max(\Delta_s,\Delta_{s'})\,\|Q_s-Q_{s'}\|_1\\
&\le\Delta_u\tanh\tfrac\eps2\Big(1-\textstyle\sum_s\pi(s)^2\Big),
\end{align*}
with equality for $K=2$, uniform prior, the guess-the-state task and binary randomised response. The bound holds for the composite of adaptive releases whose budgets, chosen from the public history, sum to $\eps$ on every path; for releases interleaved with $s$-dependent public events (then with the conditional payoff range $\Delta^*$ and a tighter conditional form); and, for an evolving secret whose transcript is $\eps$-LDP under path adjacency, for any decision about $s_t$ with the marginal prior of $s_t$.
\end{theorem}

\Cref{prop:ledger} is Bayes' rule written event by event. Its value is that, in a game that is not private, it isolates the one term the release controls; E2 shows that the other two terms are routinely an order of magnitude larger than $\eps$. \Cref{thm:gain} limits what any receiver, friendly or hostile, can extract from the release. Applied type by type, it bounds an opponent's best-response gain against a holder with a fixed strategy, and with $u=\mathbf 1[a=s]$ it bounds the accuracy gain of a Bayes-optimal attacker. It does not cover a holder that re-solves its strategy after seeing $Z$.

\section{Experimental Design}
\label{sec:mechanisms}

We fixed hypotheses, thresholds and analysis rules before the formal runs (\cref{app:prereg}). Three sampled main hypotheses (H1c, H3b, H4a) are Holm-corrected at $\alpha=0.05$; H2 is an exact certification of \cref{thm:gain} and is reported outside the ordering; all other analyses are exploratory. Units are game instances (paired, with a cluster bootstrap of $10{,}000$ resamples) or training seeds, and we report paired differences with $95\%$ CIs. Every mechanism passes an exact LDP check in every cell, and the one sampled implementation passes a $10^6$-sample black-box audit \citep{bichsel2018dpfinder} (\cref{app:e0}). All runs are exact and CPU-only: no attacker is learned, and Monte-Carlo estimates enter only the fog-of-war payoff tensors.

\paragraph{Universal mechanisms.} \UniPriv-ratio solves the LP of \cref{sec:theory} on a design set $U$ of tasks, maximising $\min_u\VoI_u(\theta)/\VoI^*_u$, and \UniPriv-add minimises $\max_u(\VoI^*_u-\VoI_u(\theta))/\Delta_u$. Both break ties lexicographically by the mean ratio (resp.\ mean gap), so the reported worst and mean values are unique. The per-task optimum $\VoI^*_u$ comes from \eqref{eq:lp}, in closed form $\max_S(v_u(S)+v_u(S^c))/(1+E)$ for two-action tasks. For $K\le12$ we enumerate all $2^K$ columns. Beyond that we use column generation with exact enumerative pricing, which matches the full LP to $10^{-7}$ up to $K=12$ and solves $K=16$ in $0.2$\,s instead of $10$--$17$ minutes. It is still exponential in $K$ and practical only up to $K\approx20$, so we make no claim of scalability in $K$; larger state spaces are summarised first, as described below.

\paragraph{Class-level \UniPriv.} A design set is only a sample of receivers, and an LP solved on it overfits (\cref{sec:e1gen}). When the holder knows the \emph{rule class}, that is, the set of decision problems any receiver in the game may face, but not which receiver it is addressing, we solve instead on a class pool: fresh draws of receiver units, mission weights and prior perturbations under the same rules, never containing a test receiver. We added this variant after the generalisation split had revealed the overfitting, so it is exploratory.

\paragraph{Evolving secrets and large state spaces.} For an evolving secret (\cref{sec:e3}) the holder chooses a per-round budget $\eps_t$ from public information only and releases \kRR$(s_t,\eps_t)$. \UniPriv-Seq chooses the schedule by dynamic programming over round, remaining budget and receiver confidence; it is exact for $K=2$ and uses a one-dimensional belief projection for $K\ge3$. Because all methods are evaluated by exact Bayesian filtering, the projection affects only the schedule. When $s$ cannot be enumerated (\cref{sec:e4}, $|S|=256$), a public summary $g:S\to[L]$ is learned from public data and the channel is solved on $[L]$. At inference time $s$ is accessed only through $Q\circ g$, so the composite is $\eps$-LDP in $s$ by post-processing.

\paragraph{Baselines.} The one-shot baselines are $k$-ary randomised response \citep{warner1965randomized}, subset selection \citep{ye2018optimal}, optimised unary encoding \citep{wang2017locally}, truncated geometric (discrete Laplace), the random partition and random threshold of \cref{thm:all,thm:ordered}, the best single bipartition, per-query budget splitting with posterior reuse (B10) and the \emph{average LP} (B8). The average LP maximises the mean ratio over the design set; it is the analogue of Bayesian persuasion, which knows the task distribution. For E3 we add the one-shot, uniform, importance-proportional, bet-on-the-first-heavy-round, heavy-uniform and sparse-vector schedules \citep{lyu2017understanding}. Every method uses the same $\eps$, adjacency, prior and Bayesian receiver, and tuning uses only the tuning split. Gaussian and Dirichlet mechanisms are not pure DP and are excluded.

\paragraph{Environments.} The \emph{exact games} are $N$-card Kuhn poker ($N=3..12$), Leduc hold'em with $3..8$ ranks and Liar's Dice with one die and $3..5$ faces, all solved to NashConv $<10^{-3}$ by CFR+ \citep{tammelin2014solving}; tasks are read off the receiver's information sets, with $200$ instances per game and perturbed stakes and deal weights. \emph{Hidden-Unit} is a wargame class in which the secret is one of $K\in\{2,\dots,12\}$ unit types, ordered or non-transitive, and the receiver is a unit facing attack, move or three-action defence decisions ($200$ instances). In \emph{monopoly pricing} the secret is the buyer's index among $K$ increasing valuations, and the receiver is a seller who posts one of the $K$ prices $v_a$ and earns $v_a\mathbf 1[a\le s]$; per-seller valuations and Dirichlet priors make these tasks single-crossing. \emph{Fog-Hex} is a $19$-hex, $6$-turn fog-of-war game with $4$ hidden unit types ($|S|=4^4=256$), described in \cref{app:foghex}. Tasks are matched on the number of \emph{effective} tasks rather than the nominal count, and cells with too few effective tasks are reported as insufficient rather than dropped.

\section{Results}
\label{sec:experiments}

E1 measures the price and asks the central practical question, whether the LP's advantage survives new receivers; E2 measures what a release costs inside a game; E3 and E4 add an evolving secret and an eavesdropper; E5--E7 test robustness.

\subsection{E1: the price on the receivers the LP was solved for}
\label{sec:e1}

On its own design set the worst-task LP wins on the worst receiver by $0.3$--$0.4$ in ratio, as it must by construction. The experiment comprises $2{,}779$ jobs and $5.8$M cells, with no LP failures. \textbf{H1a} ($K=2$ price $<10^{-6}$) holds: the largest PoU over $37{,}437$ cells is $5.6\times10^{-16}$. The built-in check of \cref{thm:all,thm:ordered} holds in every cell (maximal error $5\times10^{-7}$), and the near-threshold constructions attain the constants to $10^{-6}$ (\cref{app:h1b}).

\begin{figure}[t]
\centering
\begin{subfigure}[t]{0.46\linewidth}\includegraphics[width=\linewidth]{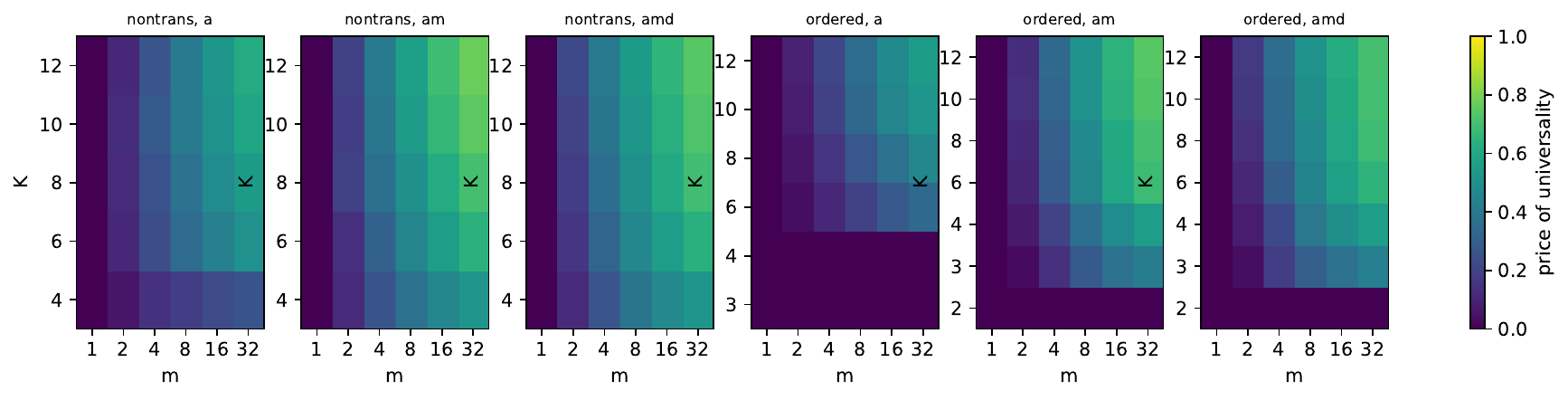}\caption{PoU phase diagram}\end{subfigure}
\begin{subfigure}[t]{0.46\linewidth}\includegraphics[width=\linewidth]{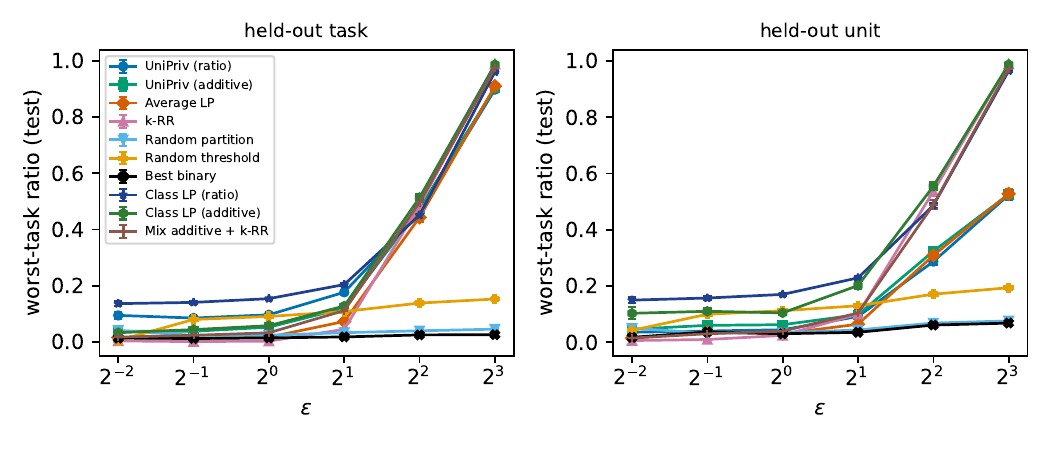}\caption{Held-out receivers}\end{subfigure}
\caption{E1. (a) Price of universality over $K$ and $\eps$ (Hidden-Unit, 8 effective tasks). (b) Worst-task ratio on held-out receiver units: sample-fitted LP, class-level LP and \kRR\ (more panels in \cref{app:h1b}).}
\label{fig:e1}
\end{figure}

\textbf{H1b} (heterogeneity drives the price). Controlling for $K$, the number of tasks and $\eps$ (cell demeaning, $6{,}600$ instance clusters, $197{,}417$ cells), both pre-registered heterogeneity measures predict PoU above the pre-registered threshold of $0.2$: the mean Jaccard distance between tasks' optimal bipartitions has partial $R^2=0.213$ $[0.207,0.219]$, and the effective rank of the gain vectors has $0.213$ $[0.206,0.220]$. Each adds $+0.062$ PoU per standard deviation, and the two measures are strongly correlated (\cref{app:h1b}). A third measure added during implementation, the number $N$ of distinct optimal bipartitions, falls below the threshold (partial $R^2=0.166$ $[0.161,0.171]$); we use it only in the phase diagram, for which \cref{thm:pou}(iii) supplies the mechanism.

\textbf{H1c} (main, in-sample). At $\eps\le2$ and in the top heterogeneity tercile, \UniPriv-ratio's worst-task ratio on the design set exceeds the average LP's by $0.217$ $[0.215,0.220]$ ($p<10^{-4}$ against the pre-registered margin of $0.10$, $6{,}551$ clusters). Because \UniPriv-ratio maximises exactly the quantity in the first column of \cref{tab:main}, a positive difference is guaranteed, and only its size and the price paid on the mean are informative. \Cref{tab:main} shows the trade-off between the two objectives: the worst receiver gains $0.3$--$0.4$ in ratio at $\eps\le2$, while the mean ratio is $0.05$--$0.13$ below the average LP's. Ordered and non-transitive classes differ little once effective tasks are matched ($0.43$ vs.\ $0.37$ at $K=10$, $\eps=1$); the gap seen in the pilot came from an unequal number of effective tasks. On the additive criterion, the ratio-optimal channel's worst gap at $\eps=2$--$4$ is $2$--$3$ times that of \UniPriv-add ($K=12$: $0.076$ vs.\ $0.034$), as \cref{thm:additive} predicts.

\begin{table*}[t]
\caption{E1, \emph{in-sample}: worst-task competitive ratio (mean ratio in parentheses) on the design set the LPs were solved on, $8$ effective tasks, $200$ instances (Liar's Dice $50$), owner $0$ for games; \UniPriv-ratio optimises the first column directly (held-out receivers in \cref{tab:gen2}); best in bold.}
\label{tab:main}
\centering\small
\begin{tabular}{llrccccc}
\toprule
Environment & $K$ & $\varepsilon$ & \textsc{UniPriv}-ratio & \textsc{UniPriv}-add & Average LP (B8) & $k$-RR & Threshold \\
\midrule
Hidden-Unit, ordered & 10 & 1 & \textbf{0.43 (0.48)} & 0.08 (0.51) & 0.06 (0.61) & 0.00 (0.10) & 0.15 (0.32) \\
 & 10 & 2 & \textbf{0.51 (0.57)} & 0.15 (0.58) & 0.15 (0.67) & 0.01 (0.24) & 0.17 (0.34) \\
 & 10 & 4 & \textbf{0.72 (0.77)} & 0.45 (0.79) & 0.55 (0.85) & 0.26 (0.68) & 0.17 (0.34) \\
Hidden-Unit, non-transitive & 10 & 1 & \textbf{0.37 (0.42)} & 0.03 (0.40) & 0.04 (0.51) & 0.00 (0.11) & 0.00 (0.14) \\
 & 10 & 2 & \textbf{0.47 (0.52)} & 0.09 (0.51) & 0.16 (0.60) & 0.01 (0.25) & 0.02 (0.17) \\
 & 10 & 4 & \textbf{0.74 (0.77)} & 0.46 (0.78) & 0.59 (0.84) & 0.34 (0.71) & 0.07 (0.21) \\
Kuhn poker, 12 cards & 12 & 1 & \textbf{0.68 (0.79)} & 0.26 (0.83) & 0.08 (0.88) & 0.00 (0.18) & 0.15 (0.53) \\
 & 12 & 2 & \textbf{0.73 (0.81)} & 0.31 (0.81) & 0.58 (0.86) & 0.01 (0.32) & 0.16 (0.47) \\
Leduc, 8 ranks & 8 & 1 & \textbf{0.43 (0.58)} & 0.06 (0.59) & 0.02 (0.72) & 0.00 (0.28) & 0.04 (0.43) \\
 & 8 & 2 & \textbf{0.43 (0.60)} & 0.07 (0.63) & 0.03 (0.73) & 0.00 (0.42) & 0.03 (0.40) \\
Liar's Dice, 1 die, 5 faces & 5 & 1 & \textbf{0.55 (0.65)} & 0.27 (0.66) & 0.20 (0.74) & 0.27 (0.57) & 0.20 (0.53) \\
 & 5 & 2 & \textbf{0.67 (0.74)} & 0.43 (0.76) & 0.39 (0.81) & 0.48 (0.76) & 0.22 (0.52) \\
Monopoly pricing & 10 & 1 & \textbf{0.58 (0.64)} & 0.26 (0.63) & 0.27 (0.72) & 0.03 (0.21) & 0.15 (0.30) \\
 & 10 & 2 & \textbf{0.77 (0.80)} & 0.63 (0.79) & 0.62 (0.84) & 0.30 (0.50) & 0.23 (0.34) \\
\bottomrule
\end{tabular}
\end{table*}

\begin{table*}[t]
\caption{E1, \emph{held-out receiver units} (test split of the $60/20/20$ split by receiver): worst-task ratio / mean retention, averaged over $K\in\{6,8,10\}$, $200$ instances each. Class-level mechanisms are solved on a $400$-task pool of fresh receivers from the same rules (``train units only'': same size, training unit types only); best worst-task value in bold.}
\label{tab:gen2}
\centering\footnotesize
\setlength{\tabcolsep}{3pt}
\begin{tabular}{lrccccccc}
\toprule
Relation & $\varepsilon$ & \textsc{UniPriv}-add (sample) & Class ratio & Class add & Class, train units only & Mix with $k$-RR & $k$-RR & Threshold \\
\midrule
Ordered & 0.5 & 0.09 / 0.05 & 0.18 / 0.05 & 0.16 / 0.06 & 0.09 / 0.05 & 0.05 / 0.03 & 0.01 / 0.02 & \textbf{0.20 / 0.05} \\
 & 1 & 0.09 / 0.10 & \textbf{0.20 / 0.10} & 0.14 / 0.12 & 0.08 / 0.10 & 0.05 / 0.07 & 0.03 / 0.05 & \textbf{0.20 / 0.09} \\
 & 2 & 0.09 / 0.21 & \textbf{0.24 / 0.22} & 0.22 / 0.27 & 0.09 / 0.21 & 0.10 / 0.19 & 0.10 / 0.18 & 0.22 / 0.19 \\
 & 4 & 0.23 / 0.46 & 0.46 / 0.54 & \textbf{0.52 / 0.66} & 0.23 / 0.46 & 0.43 / 0.61 & 0.49 / 0.66 & 0.26 / 0.33 \\
 & 8 & 0.41 / 0.64 & 0.97 / 0.98 & \textbf{0.99 / 0.99} & 0.41 / 0.64 & \textbf{0.99 / 0.99} & \textbf{0.99 / 0.99} & 0.29 / 0.39 \\
\midrule
Non-transitive & 0.5 & 0.04 / 0.04 & \textbf{0.14 / 0.04} & 0.07 / 0.05 & 0.04 / 0.04 & 0.02 / 0.02 & 0.01 / 0.02 & 0.03 / 0.03 \\
 & 1 & 0.04 / 0.09 & \textbf{0.14 / 0.09} & 0.07 / 0.11 & 0.03 / 0.09 & 0.02 / 0.06 & 0.02 / 0.05 & 0.02 / 0.05 \\
 & 2 & 0.10 / 0.23 & \textbf{0.22 / 0.24} & 0.19 / 0.28 & 0.11 / 0.24 & 0.11 / 0.22 & 0.10 / 0.22 & 0.04 / 0.12 \\
 & 4 & 0.42 / 0.61 & 0.51 / 0.62 & \textbf{0.59 / 0.72} & 0.43 / 0.62 & 0.55 / 0.71 & 0.58 / 0.73 & 0.08 / 0.21 \\
 & 8 & 0.64 / 0.83 & 0.96 / 0.98 & \textbf{0.99 / 0.99} & 0.66 / 0.84 & 0.96 / 0.98 & \textbf{0.99 / 0.99} & 0.10 / 0.24 \\
\bottomrule
\end{tabular}
\end{table*}

\subsection{E1: does the advantage survive new receivers?}
\label{sec:e1gen}

It does not, unless the LP is solved on the rule class, and even then it beats the parameter-free mechanisms only on non-transitive classes at small budgets (\cref{tab:gen2}, \cref{fig:e1}b). With tasks split $60/20/20$ by receiver, the in-sample advantage shrinks to about $0.1$ on held-out tasks and vanishes on held-out receiver \emph{units}, and at $\eps\ge4$ the task-agnostic \kRR\ beats every tailored channel: the LP has overfit the particular receivers it was solved on. Solving it instead on a class pool of $400$ fresh receivers from the same rules restores an advantage on held-out units, to an extent that depends on the regime. On \emph{ordered} classes at $\eps\le2$ the class-level LP ties the random threshold of \cref{thm:ordered} ($0.18$--$0.24$ vs.\ $0.20$--$0.22$, with the threshold ahead at $\eps=0.5$), so the LP adds nothing that the theorem does not already provide. On \emph{non-transitive} classes at $\eps\le2$ it is the best of all mechanisms ($0.14$--$0.22$ vs.\ at most $0.11$), the one regime in which solving an LP pays off. At $\eps\ge4$ class-level \UniPriv-add ties \kRR. A pool of the same size restricted to training units performs like the sample-fitted LP, so what the LP needs is to have seen every receiver \emph{type}; mixing it with \kRR\ does not help. Every positive claim for the LP thus assumes a known rule class.

\subsection{E2: what a release costs inside a game}
\label{sec:e2}

The ledger identity holds to machine precision, the gain bound holds in every cell but is loose at small $\eps$, and the rules and strategies leak far more than the release does. We insert $Z$ as a public chance node at the root of the game (in a two-release variant, $\eps/2$ at the root and after each public card), giving $110$ jobs and $12{,}573$ cells. The identity of \cref{prop:ledger} holds to $1.8\times10^{-14}$, and the release account never exceeds $\eps$ (or $\sum_t\eps_t$ with two releases; ratio exactly $1.000$).

\textbf{H2} (certification). The bound of \cref{thm:gain}, applied type by type with the opponent's pure strategies as actions, is violated in none of $9{,}573$ cells for any of four quantities: the opponent's best-response gain against the holder's fixed equilibrium strategy, its gain after both players re-solve the augmented game, and the accuracy gain of Bayes-optimal attackers who do and do not know the opponent's cards; for the re-solved gain, which the theorem does not cover, this is an observation only. The ratio of gain to bound has median $0.15$ and maximum $0.67$ for the fixed-strategy gain (Liar's Dice at large $\eps$), and median $0.23$ and maximum $0.94$ for the attacker. At small $\eps$ the bound is loose by an order of magnitude, because $\Delta_c$ is the opponent's full payoff range.

Re-solving recovers more than half of the leaked value: the re-solved gain is below the fixed-strategy gain in $99.8\%$ of cells ($0.13$ vs.\ $0.34$). Whole-transcript privacy fails even without any release ($\delta(\eps)=0.83$ at $\eps=1$, because equilibrium strategies leak), and forced reveals in Leduc push it to $0.89$--$0.95$ while the release account stays at $\eps$ (\cref{fig:e2}, \cref{app:e2fig}).

\subsection{E3: scheduling the budget for an evolving secret}
\label{sec:e3}

The schedule wins in aggregate but in only half of the cells, and its absolute gain is small unless the budget is large, a reveal can be awaited or the horizon is long. The secret $s_t\in[K]$ resamples each round with probability $\lambda$ and is force-revealed with probability $h$; the receiver's task in each round is to guess it, with publicly announced weights that are uniform, late-loaded or randomly arriving, under \texttt{path} adjacency. The grid has $1{,}728$ cells $\times$ $200$ instances $\times$ $500$ trajectories and $14$ schedules. \textbf{H3a} (negative control, $K=2$, static secret) holds: the DP and a one-shot release agree to $10^{-14}$, as the Blackwell argument requires.

\textbf{H3b} (main). Where the secret moves and importance is non-uniform, \UniPriv-Seq retains $22.1\%$ more value than the strongest single baseline in each cell, CI $[22.08,22.15]$ (pooled over $864$ cells $\times$ $200$ instances), $p<10^{-4}$ against a $10\%$ margin, yet only $436$ of the $864$ cells pass individually. The relative gain is ill-conditioned where the baseline retains little ($57$ cells retain under $0.05$ and average $+41\%$), so we also report the \emph{absolute} gain in retained value on a scale from no release ($0$) to full information ($1$). It averages $+0.048$ (median $+0.024$; retention $0.32\to0.37$), with a CI above zero in $714/864$ cells, $\ge+0.02$ in $462$ and $\ge+0.05$ in $299$. The schedule is worth little at small budgets ($+0.007$ at $\eps=1$, $+0.018$ at $\eps=2$) and matters only at $\eps\ge4$ ($+0.048$; $+0.120$ at $\eps=8$).

The strongest baseline is almost always \emph{bet everything on the first heavy round} ($676/864$ cells), and at $h=0$, $T\le20$ the DP coincides with it (\cref{fig:e3} in \cref{app:e3}). The schedule improves on this baseline in three situations. When a forced reveal is likely, it pays to wait for the reveal before spending ($h=0.3$: $72\%$ of cells pass, $+39\%$ relative, $+0.07$ absolute). Over long horizons the secret drifts, and releasing again after it has changed pays off ($T=50$: $72\%$, $+43\%$, $+0.06$). With a large budget, splitting it across rounds beats spending it at once ($\eps=8$: $77\%$, $+39\%$, $+0.12$). Reveal-aware scheduling beats reveal-blind scheduling by $+1\%$ ($h=0.1$) and $+7\%$ ($h=0.3$). For a static secret with $N$ queries arriving in sequence, one universal release beats per-query tailored releases with posterior reuse for every $N\ge2$.

\begin{figure}[t]
\centering
\begin{subfigure}[t]{0.46\linewidth}\includegraphics[width=\linewidth]{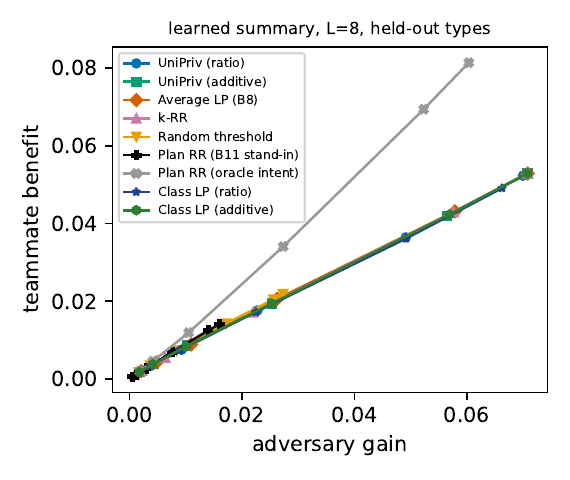}\caption{Benefit vs.\ opponent gain}\end{subfigure}
\begin{subfigure}[t]{0.46\linewidth}\includegraphics[width=\linewidth]{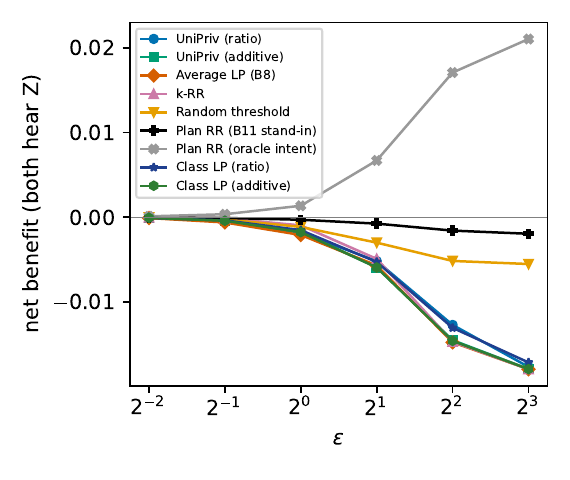}\caption{Net value vs.\ $\eps$}\end{subfigure}
\caption{E4 (Fog-Hex, learned summary). (a) Every deployable mechanism lies on one benefit--gain line as $\eps$ varies; only the intent oracle leaves it. (b) Net value when both sides hear $Z$ is negative for $\eps\ge0.5$.}
\label{fig:e4}
\end{figure}

\subsection{E4: a large state space with an eavesdropper}
\label{sec:e4}

The pre-registered hypothesis fails: in a zero-sum game every deployable release lies on one benefit-versus-leakage line and has negative net value. In Fog-Hex (\cref{app:foghex}) the holder's four unit types are the secret, a teammate chooses a plan, and an opponent chooses a plan and hears $Z$. We use $10$ seeds $\times$ $120$ contexts split $6/2/2$ by teammate type, learned, strength and random summaries with $L\in\{2,\dots,16\}$ ($160$ jobs). Each cell solves the zero-sum matrix game exactly three times, giving $V_0$ (no $Z$), $V_R$ (only the teammate hears $Z$) and $V_B$ (both hear it and re-solve), and reports the teammate's benefit $V_R-V_0$, the opponent's gain $V_R-V_B$ and the net value $V_B-V_0$.

\textbf{H4a} (main) \emph{fails}. The hypervolume of \UniPriv-add in the benefit-versus-gain plane ties that of the average LP (pooled over $L$: $1.350$ vs.\ $1.362\times10^{-3}$; paired difference $-1.2$, CI $[-2.8,0.3]$, $\times10^{-5}$) and beats only the plan-recommendation baseline B11 ($+4.9$ $[3.6,6.4]\times10^{-4}$); H4b, on held-out teammate types, is also a tie. \Cref{fig:e4}a shows why: every deployable channel lies on one line (per-seed OLS slope $0.76$, $R^2=1.00$ at $L=8$). In a zero-sum game the teammate and the eavesdropper exploit $Z$ symmetrically and the eavesdropper re-solves, so changing the channel only moves a point along the line, and the net value is negative at every $\eps\ge0.5$ ($-0.18$ to $-0.22$ of full information at $\eps=4$). Only an oracle that knows the teammate's utility and broadcasts an intent instead of the state has positive net value ($+0.21$), and the unknown-utility setting rules out exactly that.

The learned summary doubles the hypervolume of random binning and beats strength binning by $25$--$40\%$, and column generation is exact ($9\times10^{-8}$ from the full LP) and $3{,}000\times$ faster at $L=16$. E1's in-sample result reappears: \UniPriv-ratio leads the average LP by $+0.34$ $[0.32,0.36]$ on the design contexts at $\eps\le2$ but by only $+0.08$ $[0.055,0.104]$ on held-out teammate types (\cref{tab:e4}). A class pool of $240$ contexts adds only $+0.02$ $[0.006,0.042]$, even when restricted to in-sample types, so the in-sample number reflects overfitting to $72$ contexts and a realistic worst-context advantage is $0.03$--$0.10$. A post-hoc common-interest interpolation ($u_R=(1-\lambda)U+\lambda C$, $u_E=-(1-\lambda)U+\lambda C$; \cref{app:e4nz}) tests the zero-sum explanation directly: the line dissolves ($R^2$ $1.00\to0.40$), net value turns positive in every seed from $\lambda=\tfrac12$, and the tie between \UniPriv-add and the average LP persists at every $\lambda$.

\subsection{E5--E7: robustness and ablations}
\label{sec:e5}

These exploratory analyses use Hidden-Unit ($K=8$) and the E2 games. Ranking mechanisms by mean value is robust to the receiver's belief; ranking them by worst-task value is not, below $\eps=4$. With empirical priors from $10$--$1{,}000$ samples or mis-calibrated temperatures, the mean-value ranking agrees with that under the exact receiver (Kendall $\tau\ge0.92$), whereas the worst-task ranking is stable only at $\eps\ge4$ ($\tau=0.83$--$1.00$, against $0.27$--$0.58$ below; \cref{app:e5}). At $\eps\le1$, $\VoI^*_\eps$ is of order $10^{-3}$, so any imperfect belief makes every worst-task incremental value negative. Post-hoc recalibration hurts over-confident receivers ($-0.12$ $[-0.17,-0.08]$), and reading $Z$ literally loses on every mechanism.

The worst-task advantage also disappears when the receiver's prior is off by a total variation of the order of $\VoI^*_\eps$ (TV $0.05$--$0.1$ for $\eps\le1$, $0.3$ for $\eps=4$), when both players' strategies drift $10\%$ toward uniform (Kuhn keeps $+0.26$, Leduc loses it), and when half of the test tasks come from outside the design class ($\eps=2$: $0.215\to0.041$; \kRR\ is unaffected and wins at $\eps\ge4$). Per-unit \kRR\ protects a unit of a without-replacement configuration up to $2\times$ worse than nominal, and $k$ colluding receivers learn about half of what one $k\eps$ release gives. In an ablation, restricting the LP's columns to constant and singleton patterns gives exactly \kRR's worst-task ratio, and the full staircase adds $+0.247$ $[0.243,0.251]$, so the worst-receiver improvement comes entirely from non-singleton patterns.

\section{Related Work}
\label{sec:related}

\paragraph{Extremal LDP mechanisms.} The staircase structure of extremal $\eps$-LDP channels, the LP for a known utility and the binary optimality of randomised response are due to \citet{kairouz2016extremal}; randomised response, subset selection and unary encodings \citep{warner1965randomized,ye2018optimal,wang2017locally} are its best-known instances, and \citet{duchi2013local} give minimax rates under local privacy. Universally optimal central-DP mechanisms exist for counting queries \citep{ghosh2012universally} but not beyond them \citep{brenner2014impossibility}. \Cref{thm:all} is the quantitative analogue for decision-theoretic value under LDP: no mechanism is universally optimal for $K\ge3$, and the worst-case price is exactly $1-1/(2^{K-1}-1)$.

\paragraph{Robust information design.} Bayesian persuasion \citep{kamenica2011bayesian} chooses a signal to maximise the sender's expected utility given the receiver's, and our average-LP baseline is its privacy-constrained analogue. The closest work is robust persuasion, in which the sender does not know the receiver's preferences or beliefs and optimises a worst case: adversarial information \citep{dworczak2022robust}, an unknown receiver prior \citep{kosterina2022persuasion} or an unknown private source \citep{hu2021robust}. In our problem the sender is constrained to $\eps$-LDP, the objective is the \emph{receiver's} value relative to its own tailored optimum, and the worst case is over a finite task set, which makes the problem a $2^K$-variable LP with exact constants. We measure value as in \citet{howard1966information}, and the Blackwell dominance \citep{blackwell1953equivalent} of a one-shot release for a static binary secret is the negative control of E3.

\paragraph{Privacy in games and sequential release.} Differentially private self-play \citep{qiao2024selfplay} protects training trajectories, a different privacy unit, so we compare with it only conceptually. E3 compares \UniPriv-Seq with strong explicit schedules, including the sparse-vector family \citep{lyu2017understanding}, rather than claiming a new scheduling method. Pufferfish \citep{kifer2014pufferfish} formalises correlated secrets, the issue that our \texttt{swap} accounting in E6 quantifies, and black-box auditing of DP implementations \citep{bichsel2018dpfinder} is the model for our E0 audit.

\section{Conclusion and Limitations}
\label{sec:conclusion}

The price of releasing one private state to receivers with unknown utilities is computable, with exact worst-case constants, lower bounds driven by heterogeneity, and an additive counterpart that stays bounded only when the secrets are ordered. Inside a game the release can be accounted for exactly even when the rules are not private, and its value to any receiver is at most $\Delta\tanh(\eps/2)(1-\sum\pi^2)$. Optimising the channel helps less than the theory might suggest. The LP helps the worst receiver rather than the average one and overfits the receivers it was solved on; solved on the rule class, it beats the random threshold only on non-transitive classes at small budgets, and its advantage is fragile under misspecification. Against a zero-sum eavesdropper it is net-negative, which the general-sum interpolation attributes to the payoff rather than to the channel. In practice we would deploy the parameter-free mechanisms of the theorems, a random bipartition or threshold, with \kRR\ at large budgets.

These conclusions have limits. \Cref{thm:ordered} is proved only for two actions, and its extension to multi-action ordered tasks is open (\cref{rem:multi}). The gain bound assumes a fixed holder strategy and does not cover players who re-solve after the release, where E2 offers observations but no guarantee, and the $\sqrt K$ rate is informative only far beyond our state spaces. The LP has $2^K$ variables and is practical only up to $K\approx20$, and for $K\ge3$ \UniPriv-Seq schedules through a belief projection. The class-level LP, the only variant that generalises, assumes a known rule class, and both it and the general-sum interpolation were added after pre-registration. Fog-Hex, our one large environment, is self-built with exact rather than learned attackers, and the pre-registration record is self-hosted (\cref{app:prereg}).

\section*{Impact Statement}
This paper studies how to release a private state to decision-makers under local differential privacy and quantifies what such a release can and cannot guarantee. The intended effect is to make privacy accounting in multi-agent settings (games, simulations, assistants that broadcast summaries of private state) more accurate: our ledger result shows which part of an observer's inference is attributable to the release and which to rules and strategies, and our gain bound limits what any observer, friendly or adversarial, can extract. The environments are abstract board and card games; no human data are used. The same mechanisms could in principle be used to broadcast information in adversarial settings, which is why we report net value rather than receiver value alone and show that in a zero-sum game with an eavesdropper universal release is net-negative.

\section*{Disclosure of AI Use}
AI was used for editorial purposes, and all outputs were inspected by the authors to ensure accuracy and originality.

\bibliography{main}

\begin{thebibliography}{19}
\providecommand{\natexlab}[1]{#1}
\providecommand{\url}[1]{\texttt{#1}}
\expandafter\ifx\csname urlstyle\endcsname\relax
  \providecommand{\doi}[1]{doi: #1}\else
  \providecommand{\doi}{doi: \begingroup \urlstyle{rm}\Url}\fi

\bibitem[Bichsel et~al.(2018)Bichsel, Gehr, Drachsler-Cohen, Tsankov, and
  Vechev]{bichsel2018dpfinder}
Bichsel, B., Gehr, T., Drachsler-Cohen, D., Tsankov, P., and Vechev, M.
\newblock {DP-Finder}: Finding differential privacy violations by sampling and
  optimization.
\newblock In \emph{ACM Conference on Computer and Communications Security},
  pp.\  508--524, 2018.

\bibitem[Blackwell(1953)]{blackwell1953equivalent}
Blackwell, D.
\newblock Equivalent comparisons of experiments.
\newblock \emph{The Annals of Mathematical Statistics}, 24\penalty0
  (2):\penalty0 265--272, 1953.

\bibitem[Brenner \& Nissim(2014)Brenner and Nissim]{brenner2014impossibility}
Brenner, H. and Nissim, K.
\newblock Impossibility of differentially private universally optimal
  mechanisms.
\newblock \emph{SIAM Journal on Computing}, 43\penalty0 (5):\penalty0
  1513--1540, 2014.

\bibitem[Clopper \& Pearson(1934)Clopper and Pearson]{clopper1934use}
Clopper, C.~J. and Pearson, E.~S.
\newblock The use of confidence or fiducial limits illustrated in the case of
  the binomial.
\newblock \emph{Biometrika}, 26\penalty0 (4):\penalty0 404--413, 1934.

\bibitem[Duchi et~al.(2013)Duchi, Jordan, and Wainwright]{duchi2013local}
Duchi, J.~C., Jordan, M.~I., and Wainwright, M.~J.
\newblock Local privacy and statistical minimax rates.
\newblock In \emph{IEEE Symposium on Foundations of Computer Science (FOCS)},
  pp.\  429--438, 2013.

\bibitem[Dworczak \& Pavan(2022)Dworczak and Pavan]{dworczak2022robust}
Dworczak, P. and Pavan, A.
\newblock Preparing for the worst but hoping for the best: Robust ({B}ayesian)
  persuasion.
\newblock \emph{Econometrica}, 90\penalty0 (5):\penalty0 2017--2051, 2022.

\bibitem[Ghosh et~al.(2012)Ghosh, Roughgarden, and
  Sundararajan]{ghosh2012universally}
Ghosh, A., Roughgarden, T., and Sundararajan, M.
\newblock Universally utility-maximizing privacy mechanisms.
\newblock \emph{SIAM Journal on Computing}, 41\penalty0 (6):\penalty0
  1673--1693, 2012.

\bibitem[Howard(1966)]{howard1966information}
Howard, R.~A.
\newblock Information value theory.
\newblock \emph{IEEE Transactions on Systems Science and Cybernetics},
  2\penalty0 (1):\penalty0 22--26, 1966.

\bibitem[Hu \& Weng(2021)Hu and Weng]{hu2021robust}
Hu, J. and Weng, X.
\newblock Robust persuasion of a privately informed receiver.
\newblock \emph{Economic Theory}, 72:\penalty0 909--953, 2021.

\bibitem[Kairouz et~al.(2016)Kairouz, Oh, and Viswanath]{kairouz2016extremal}
Kairouz, P., Oh, S., and Viswanath, P.
\newblock Extremal mechanisms for local differential privacy.
\newblock \emph{Journal of Machine Learning Research}, 17\penalty0
  (17):\penalty0 1--51, 2016.

\bibitem[Kamenica \& Gentzkow(2011)Kamenica and Gentzkow]{kamenica2011bayesian}
Kamenica, E. and Gentzkow, M.
\newblock Bayesian persuasion.
\newblock \emph{American Economic Review}, 101\penalty0 (6):\penalty0
  2590--2615, 2011.

\bibitem[Kifer \& Machanavajjhala(2014)Kifer and
  Machanavajjhala]{kifer2014pufferfish}
Kifer, D. and Machanavajjhala, A.
\newblock Pufferfish: A framework for mathematical privacy definitions.
\newblock \emph{ACM Transactions on Database Systems}, 39\penalty0
  (1):\penalty0 1--36, 2014.

\bibitem[Kosterina(2022)]{kosterina2022persuasion}
Kosterina, S.
\newblock Persuasion with unknown beliefs.
\newblock \emph{Theoretical Economics}, 17\penalty0 (3):\penalty0 1075--1107,
  2022.

\bibitem[Lyu et~al.(2017)Lyu, Su, and Li]{lyu2017understanding}
Lyu, M., Su, D., and Li, N.
\newblock Understanding the sparse vector technique for differential privacy.
\newblock \emph{Proceedings of the VLDB Endowment}, 10\penalty0 (6):\penalty0
  637--648, 2017.

\bibitem[Qiao \& Wang(2024)Qiao and Wang]{qiao2024selfplay}
Qiao, D. and Wang, Y.-X.
\newblock Differentially private reinforcement learning with self-play.
\newblock In \emph{Advances in Neural Information Processing Systems},
  volume~37, 2024.
\newblock arXiv:2404.07559.

\bibitem[Tammelin(2014)]{tammelin2014solving}
Tammelin, O.
\newblock Solving large imperfect information games using {CFR+}.
\newblock Technical report, arXiv:1407.5042, 2014.

\bibitem[Wang et~al.(2017)Wang, Blocki, Li, and Jha]{wang2017locally}
Wang, T., Blocki, J., Li, N., and Jha, S.
\newblock Locally differentially private protocols for frequency estimation.
\newblock In \emph{USENIX Security Symposium}, pp.\  729--745, 2017.

\bibitem[Warner(1965)]{warner1965randomized}
Warner, S.~L.
\newblock Randomized response: A survey technique for eliminating evasive
  answer bias.
\newblock \emph{Journal of the American Statistical Association}, 60\penalty0
  (309):\penalty0 63--69, 1965.

\bibitem[Ye \& Barg(2018)Ye and Barg]{ye2018optimal}
Ye, M. and Barg, A.
\newblock Optimal schemes for discrete distribution estimation under locally
  differential privacy.
\newblock \emph{IEEE Transactions on Information Theory}, 64\penalty0
  (8):\penalty0 5662--5676, 2018.

\end{thebibliography}
\bibliographystyle{icml2027}

\newpage
\appendix
\onecolumn
\section{Proofs}
\label{app:proofs}

Throughout the appendix $E=e^{\eps}$, and ``n.p.'' abbreviates \emph{nonempty proper} ($\emptyset\ne S\subsetneq[K]$). For a task with gains $h_a=\pi\odot g_a$ (\cref{sec:setting}), and recalling that the pattern $p_S$ equals $E$ on $S$ and $1$ elsewhere, we write
\begin{gather}
c_a=\sum_sh_a(s)\le0,
\qquad
h_a(S)=\sum_{s\in S}h_a(s),
\notag\\
\langle p_S,h_a\rangle=c_a+(E-1)h_a(S),
\label{eq:patternmargin}
\end{gather}
where $c_a\le0$ because the default action $a_0$ is prior-optimal. By \eqref{eq:patternmargin}, a pattern's value $v_u(S)=\max_a\langle p_S,h_a\rangle$ depends only on how much of each action's gain the pattern covers. In particular the two constant patterns are worthless, $v_u(\emptyset)=v_u([K])=0$: their margins are $c_a\le0$ and $Ec_a\le0$, while $a_0$ contributes $0$. For a two-action task we write $h$ for its one nontrivial gain and set
\[
h^+=\sum_{s:h(s)>0}h(s),\qquad
h^-=\sum_{s:h(s)<0}|h(s)|,\qquad
S^+=\{s:h(s)>0\},\qquad
c=h^+-h^-\le0 .
\]

\subsection{Staircase lemma, feasibility and the two-action oracle}

\begin{lemma}[\citealp{kairouz2016extremal}]
\label{lem:staircase}
(i) $q\in\R^K_{\ge0}\setminus\{0\}$ satisfies $\max q\le E\min q$ iff $q=\sum_S\theta_Sp_S$ with $\theta\ge0$. (ii) $q\mapsto\max_a\langle q,h_a\rangle$ is subadditive, so splitting a column into patterns never lowers $\VoI_u$, and \eqref{eq:lp} holds.
\end{lemma}
\begin{proof}
(i) ``$\Leftarrow$'': every pattern has entries in $\{1,E\}$, so each coordinate of a conic combination $q=\sum_S\theta_Sp_S$ lies between $\sum_S\theta_S$ and $E\sum_S\theta_S$, whence $\max q\le E\min q$.

``$\Rightarrow$'': we build the representation as a staircase, one layer per level of $q$. Order the entries $q_{(1)}\le\dots\le q_{(K)}$, let $S_j=\{s:q(s)\ge q_{(j)}\}$ for $j=2,\dots,K$, and set
\[
\theta_{S_j}=\frac{q_{(j)}-q_{(j-1)}}{E-1},
\qquad
\theta_\emptyset=\frac{Eq_{(1)}-q_{(K)}}{E-1},
\]
all other weights zero. Every weight is nonnegative; $\theta_\emptyset\ge0$ is exactly the hypothesis $\max q\le E\min q$. For any state $s$ the sets $S_j$ containing $s$ are those with $q_{(j)}\le q(s)$, so the two sums telescope:
\[
\sum_S\theta_Sp_S(s)
=\theta_\emptyset+\sum_{j\ge2}\theta_{S_j}+(E-1)\!\!\sum_{j:\,q_{(j)}\le q(s)}\!\!\theta_{S_j}
=\frac{Eq_{(1)}-q_{(K)}}{E-1}+\frac{q_{(K)}-q_{(1)}}{E-1}+\bigl(q(s)-q_{(1)}\bigr)
=q(s).
\]

(ii) $q\mapsto\max_a\langle q,h_a\rangle$ is a maximum of linear functions, hence subadditive: splitting a column $q=\sum_S\theta_Sp_S$ into its pattern components can only increase the channel's value $\sum_z\max_a\langle Q(z\mid\cdot),h_a\rangle$. Replacing every column of an optimal channel by its patterns therefore loses nothing, which is \eqref{eq:lp}.
\end{proof}

\begin{proof}[Proof of \cref{lem:feasible}]
\emph{Characterisation.} Row $s$ of the channel constraint $\sum_S\theta_Sp_S=\mathbf 1$ reads
\[
\sum_S\theta_S\bigl(1+(E-1)\mathbf 1[s\in S]\bigr)=\sum_S\theta_S+(E-1)\rho_s=1 ,
\]
so $\theta\ge0$ is feasible iff every inclusion rate $\rho_s$ equals the common value $\rho=(1-\sum_S\theta_S)/(E-1)$.

\emph{Cost identity.} Summing the $K$ rows and using $\sum_sp_S(s)=\cost(S)$ gives $\sum_S\theta_S\cost(S)=K$.

\emph{Weight bound.} Fix a n.p.\ $S$ and consider the remainder
\[
\ell=\mathbf 1-\theta_Sp_S=\sum_{S'\ne S}\theta_{S'}p_{S'},
\]
a conic combination of patterns. It is nonzero, because $\theta_Sp_S=\mathbf 1$ is impossible: $p_S$ is nonconstant for n.p.\ $S$. By \cref{lem:staircase}(i) applied to $\ell$, $\max\ell\le E\min\ell$. Since $\ell$ equals $1-E\theta_S$ on $S$ and $1-\theta_S$ off $S$, this reads
\[
1-\theta_S\le E(1-E\theta_S),
\qquad\text{i.e.}\qquad
(E^2-1)\,\theta_S\le E-1 ,
\]
i.e.\ $\theta_S\le1/(1+E)$.
\end{proof}

\begin{lemma}[two-action oracle]
\label{lem:twoaction}
Consider a task with one non-default action and gain $h=h_a$. Then
\[
\VoI^*_u(\eps)=\frac{\bigl(c+(E-1)h^+\bigr)^+}{1+E}=\frac{\max_S\bigl(v_u(S)+v_u(S^c)\bigr)}{1+E},
\]
attained by binary randomised response on the bipartition $\{S^+,(S^+)^c\}$. Consequently $u$ is effective iff $\eps>\log(h^-/h^+)$, and $\VoI^*_u\le(E-1)h^+/(1+E)$.
\end{lemma}
\begin{proof}
\emph{Step 1: reduce to a binary channel.} Fix any $\eps$-LDP channel and merge all outputs whose margin $\langle Q(z\mid\cdot),h\rangle$ is positive into a single column $q$, the remaining outputs into $\mathbf 1-q$. Merging sums columns, which preserves the pairwise ratio constraints, and it preserves the value, which is the sum of the positive margins. Hence
\[
\VoI^*_u=\max\{\langle q,h\rangle:q\in P\},
\qquad
P=\{q\in[0,1]^K:\ q(s)\le Eq(s'),\ 1-q(s)\le E(1-q(s'))\ \ \forall s,s'\}.
\]

\emph{Step 2: reduce to two scalars.} Membership in $P$ depends on $q$ only through $m=\min q$ and $M=\max q$, and once $(m,M)$ is feasible every $q$ with entries in $[m,M]$ is feasible. At a fixed $(m,M)$ the inner product is maximised by setting $q=M$ on $S^+$ and $q=m$ elsewhere, so
\[
\VoI^*_u=\max_{(m,M)\in R}\ \bigl(Mh^+-mh^-\bigr),
\qquad
R=\{0\le m\le M\le1,\ M\le Em,\ 1-m\le E(1-M)\}.
\]

\emph{Step 3: solve the two-dimensional LP.} $R$ is a triangle with vertices $(0,0)$, $(1,1)$ and $\bigl(\frac1{1+E},\frac E{1+E}\bigr)$, where the linear objective takes the values $0$, $c$ and
\[
\frac{Eh^+-h^-}{1+E}=\frac{c+(E-1)h^+}{1+E},
\]
respectively. Since $c\le0$, the maximum is $\bigl(c+(E-1)h^+\bigr)^+/(1+E)$, and the third vertex is exactly binary randomised response on $\{S^+,(S^+)^c\}$: output probability $\frac E{1+E}$ on $S^+$ and $\frac1{1+E}$ off it.

\emph{Step 4: the bipartition form and the corollaries.} For a two-action task, \eqref{eq:patternmargin} gives $v_u(S)=(c+(E-1)h(S))^+$. If $v_u(S)$ and $v_u(S^c)$ were both positive, adding the two margins would give $(1+E)c>0$, contradicting $c\le0$; so at most one is positive and
\[
v_u(S)+v_u(S^c)=\max\bigl(v_u(S),v_u(S^c)\bigr)\le v_u(S^+),
\]
because $h(S)\le h^+$ for every $S$. At $S=S^+$ the complement term vanishes, which gives the second expression for $\VoI^*_u$. Effectiveness: $c+(E-1)h^+=Eh^+-h^->0$ iff $\eps>\log(h^-/h^+)$. The final bound uses $c\le0$.
\end{proof}

\subsection{\Cref{thm:all,thm:ordered}}

\begin{proof}[Proof of \cref{thm:all}]
\emph{Guarantee.} First, $M_{\rm rp}$ is feasible: each state lies in $2^{K-1}-1$ of the $2^K-2$ n.p.\ sets, so all inclusion rates equal $\frac{2^{K-1}-1}{(2^{K-1}-1)(1+E)}=\frac1{1+E}$. Now let $\theta^*$ be optimal in \eqref{eq:lp}. Constant patterns carry no value, every n.p.\ weight is at most $1/(1+E)$ by \cref{lem:feasible}, and $v_u\ge0$, so
\[
\VoI^*_u=\sum_{S\,\mathrm{n.p.}}\theta^*_Sv_u(S)
\le\frac1{1+E}\sum_{S\,\mathrm{n.p.}}v_u(S)
=(2^{K-1}-1)\,\VoI_u(M_{\rm rp}),
\]
since $\VoI_u(M_{\rm rp})$ is the same sum with weight $\frac1{(2^{K-1}-1)(1+E)}$ on every n.p.\ set.

\emph{Tightness.} We construct one task per n.p.\ set, each ``activated'' by exactly its own pattern. Fix $\tau$ with $0<\tau<(1-E^{-1})/(K-1)$ and, for each n.p.\ $S$, take the two-action task $u_S$ with uniform prior and gain
\[
h_S(s)=\begin{cases}1/|S|&s\in S,\\[2pt]-E(1-\tau)/(K-|S|)&s\notin S,\end{cases}
\qquad\text{so that}\qquad
c_S=1-E(1-\tau).
\]
By \eqref{eq:patternmargin} the margin of a pattern $T$ is $\mu_S(T)=1-E(1-\tau)+(E-1)h_S(T)$, and three cases cover all n.p.\ $T$. If $T=S$, then $h_S(S)=1$ and $\mu_S(S)=E\tau>0$. If $T\subsetneq S$, then $h_S(T)\le1-1/|S|$, so $\mu_S(T)\le E\tau-(E-1)/|S|$, which is negative by the choice of $\tau$ because $|S|\le K-1$. If $T\not\subseteq S$, then $h_S(T)\le1-E(1-\tau)/(K-|S|)$, so $\mu_S(T)\le E\tau-(E-1)E(1-\tau)/(K-|S|)<0$. Hence $v_S(T)=E\tau\,\mathbf 1[T=S]$: the task sees only its own pattern. \Cref{lem:twoaction} gives $\VoI^*_S=E\tau/(1+E)$, so for every feasible $\theta$ the ratio on task $u_S$ is
\[
\rho_S(\theta)=\frac{\theta_S\,E\tau}{E\tau/(1+E)}=(1+E)\,\theta_S .
\]
It remains to bound the smallest weight. By the cost identity of \cref{lem:feasible}, $\sum_{S\,\mathrm{n.p.}}\theta_S\cost(S)\le K$, while
\[
\sum_{S\,\mathrm{n.p.}}\cost(S)=\sum_{j=1}^{K-1}\binom Kj\,(jE+K-j)=K(2^{K-1}-1)(1+E).
\]
If every $\theta_S$ exceeded $1/((2^{K-1}-1)(1+E))$, the first sum would exceed $K$; so $\min_S\theta_S\le1/((2^{K-1}-1)(1+E))$, hence $\min_S\rho_S(\theta)\le1/(2^{K-1}-1)$, with equality for $M_{\rm rp}$. For $K=2$ the two n.p.\ sets form the unique bipartition, binary randomised response serves both tasks optimally, and $\rho^*=1$.
\end{proof}

\begin{proof}[Proof of \cref{thm:ordered}]
\emph{Guarantee.} $M_{\rm thr}$ is feasible: every state lies in exactly $K-1$ of the $2(K-1)$ threshold patterns, so all inclusion rates equal $1/(1+E)$. A single-crossing gain $h$ has $S^+$ equal to a threshold set or its complement, itself a threshold set, so \cref{lem:twoaction} and $v_u\ge0$ give
\[
\VoI^*_u=\frac{v_u(S^+)}{1+E}
\le\frac1{1+E}\sum_{j=1}^{K-1}\bigl[v_u([j,K))+v_u([0,j))\bigr]
=(K-1)\,\VoI_u(M_{\rm thr}).
\]

\emph{Tightness.} The pair task $\pi=\frac12(\delta_0+\delta_1)$, $g=\delta_0-\delta_1$ is single-crossing, and among the threshold patterns only $[0,1)=\{0\}$ separates state $0$ from state $1$ in the paying direction; hence $\VoI_u(M_{\rm thr})=\VoI^*_u/(K-1)$ exactly. That \emph{no} mechanism beats $1/(K-1)$ on $\mathcal O^2_K$ follows from the tightness construction of \cref{thm:all} run on the $2(K-1)$ threshold sets only: each task $u_T$ built there from a threshold set $T$ is two-action and single-crossing, is activated only by $T$, and the costs sum to
\[
\sum_{j=1}^{K-1}\bigl[\cost([j,K))+\cost([0,j))\bigr]=K(K-1)(1+E),
\]
so the pigeonhole step gives $\min_T\theta_T\le1/((K-1)(1+E))$ and a worst-case ratio at most $1/(K-1)$.
\end{proof}

\begin{remark}[multi-action ordered tasks]
\label{rem:multi}
For a task with several single-crossing gains, each pattern's value is still dominated by a threshold pattern, $v_u(S)\le\max_av_u(S^+_a)$ with $S^+_a=\{h_a>0\}$ a threshold set, but the optimal channel may spread mass over many non-threshold patterns served by different actions, and \cref{lem:feasible} only bounds that mass by $K/(E+K-1)$, which yields the weaker guarantee $\VoI_u(M_{\rm thr})\ge\frac{E+K-1}{K(1+E)}\cdot\frac{\VoI^*_u}{K-1}$. Closing this gap, or finding a multi-action task that beats $1/(K-1)$, is open.
\end{remark}

\subsection{\Cref{thm:pou}}

\begin{proof}
\emph{(i) Duality.} Dividing each task's constraint $\VoI_u(\theta)\ge t\,\VoI^*_u$ by $\VoI^*_u>0$, $\rho^*(U)$ is the optimal value of the LP
\[
\max\ t
\quad\text{s.t.}\quad
\sum_S\theta_Sr_u(S)\ge t\ \ \forall u\in U,
\qquad
\sum_S\theta_Sp_S=\mathbf 1,
\qquad
\theta\ge0 ,
\]
which is feasible (any feasible $\theta$, e.g.\ $M_{\rm rp}$, with $t=\min_u\sum_S\theta_Sr_u(S)$) and bounded ($t\le1$). Assign multipliers $\lambda_u\ge0$ to the ratio constraints and free $y_s$ to the $K$ channel rows. The $t$-column of the primal gives the dual constraint $\sum_u\lambda_u=1$, i.e.\ $\lambda\in\Delta_U$; the $\theta_S$-columns give $\langle y,p_S\rangle\ge\sum_u\lambda_ur_u(S)$ for every $S$; the objective is $\min\sum_sy_s$. Strong duality for feasible bounded LPs yields the stated programme.

\emph{(ii) Explicit certificate.} Restrict the dual to constant vectors $y_s\equiv y$. Feasibility then requires $y\,\cost(S)\ge\sum_u\lambda_ur_u(S)$ for every $S$, and the objective is $Ky$; hence, for any $\lambda\in\Delta_U$,
\[
\rho^*(U)\ \le\ K\max_S\frac{\sum_u\lambda_ur_u(S)}{\cost(S)} .
\]
Two facts turn this into the stated form. First, $\cost(S)\ge E+K-1$ for every n.p.\ $S$ (the minimum is at $|S|=1$), while constant patterns contribute nothing since $r_u(\emptyset)=r_u([K])=0$. Second, $r_u(S)\le1+E$ for every $S$: the bipartition randomised response on $\{S,S^c\}$ is feasible, so $\VoI^*_u\ge(v_u(S)+v_u(S^c))/(1+E)\ge v_u(S)/(1+E)$. With $\tilde r_u=r_u/(1+E)$ this gives $\rho^*(U)\le\gamma_K(\eps)\,\Omega_\lambda(U)$.

\emph{(iii) Near-exclusive families.} Take $\lambda_i=\cost(S_i)/C$ with $C=\sum_i\cost(S_i)$. For any pattern $S$,
\[
\sum_i\lambda_ir_{u_i}(S)\le(1+E)\Bigl[\mathbf 1\bigl[S\in\{S_1,\dots,S_N\}\bigr]\,\frac{\cost(S)}C+\eta\Bigr]:
\]
if $S=S_j$, the $j$-th term is at most $(1+E)\lambda_j=(1+E)\cost(S)/C$ and each other term is at most $(1+E)\eta\lambda_i$; if $S$ is none of the $S_i$, every term is. Hence the constant vector $y=(1+E)\bigl(\frac1C+\frac\eta{E+K-1}\bigr)$ is dual feasible (using $\cost(S)\ge E+K-1$ once more), and
\[
\rho^*(U)\ \le\ Ky\ =\ \frac{K(1+E)}C+\eta\,\gamma_K(\eps),
\]
which is the first bound; $\cost(S_i)\ge E+K-1$ for each $i$ gives $C\ge N(E+K-1)$ and the second. For the equality claim, let $U$ be an exclusive family ($\eta=0$) symmetric under a transitive permutation group. The mechanism $\theta_{S_i}=K/C$ (zero elsewhere) has equal inclusion rates by transitivity and satisfies the cost identity $\sum_i(K/C)\cost(S_i)=K$, hence is feasible by \cref{lem:feasible} with no constant-pattern mass, and gives every task $\rho_{u_i}=\theta_{S_i}\,r_{u_i}(S_i)=K(1+E)/C$, since these families have $r_{u_i}(S_i)=1+E$ by \cref{lem:twoaction}.
\end{proof}

\subsection{\Cref{thm:additive}}

For $u\in\mathcal U_2(K)$ the gains lie in $[-1,1]$, so $h^++h^-\le1$; together with $c=h^+-h^-\le0$ this gives $h^+\le\frac12$, and \cref{lem:twoaction} bounds every task in the class by
\[
\VoI^*_u\ \le\ \frac{(E-1)h^+}{1+E}\ \le\ \frac{E-1}{2(1+E)}\ =\ \frac12\tanh\frac\eps2 ,
\]
with equality for pair tasks.

\begin{lemma}[\kRR]
\label{lem:krr}
For every $u\in\mathcal U_2(K)$, $\VoI^*_u-\VoI_u(M_{k\rm RR})\le\frac{K-1}{E+K-1}$.
\end{lemma}
\begin{proof}
$k$-ary randomised response is the pattern mechanism with weight $1/(E+K-1)$ on every singleton, so by \eqref{eq:patternmargin}
\[
\VoI_u(M_{k\rm RR})
=\frac{\sum_s\bigl(c+(E-1)h(s)\bigr)^+}{E+K-1}
\ \ge\ \frac{(E-1)h^++|S^+|\,c}{E+K-1}
\ \ge\ \frac{(E-1)h^+-(K-1)(1-h^+)}{E+K-1},
\]
keeping only the states of $S^+$ in the first inequality, and using $c\le0$ with $|S^+|\le K-1$ and $c\ge-(1-h^+)$ in the second. Subtracting this from the upper bound $\VoI^*_u\le(E-1)h^+/(1+E)$ of \cref{lem:twoaction} leaves a function of $h^+$ alone, with slope
\[
\frac{(E-1)(K-2)}{(1+E)(E+K-1)}-\frac{K-1}{E+K-1}\ <\ 0
\]
(negative because $(E-1)/(1+E)<1$), so the gap is largest at $h^+=0$, where it equals $(K-1)/(E+K-1)$.
\end{proof}

\begin{lemma}[worst cases of the ratio-optimal mechanisms]
\label{lem:worst}
On $\mathcal U_2(K)$, $\VoI^*_u-\VoI_u(M_{\rm rp})\le(1-\frac1{2^{K-1}-1})\frac12\tanh\frac\eps2$; on $\mathcal O_2(K)$, $\VoI^*_u-\VoI_u(M_{\rm thr})\le\frac{K-2}{K-1}\frac12\tanh\frac\eps2$ with equality for the pair task on states $0,1$.
\end{lemma}
\begin{proof}
\cref{thm:all,thm:ordered} give $\VoI_u(M)\ge\VoI^*_u/N$ with $N=2^{K-1}-1$ for $M_{\rm rp}$ and $N=K-1$ for $M_{\rm thr}$, so in both cases
\[
\VoI^*_u-\VoI_u(M)\ \le\ \Bigl(1-\frac1N\Bigr)\VoI^*_u\ \le\ \Bigl(1-\frac1N\Bigr)\frac12\tanh\frac\eps2 .
\]
The pair task on states $0,1$ witnesses equality for $M_{\rm thr}$: it has $\VoI^*=\frac12\tanh\frac\eps2$ and ratio exactly $1/(K-1)$ (\cref{thm:ordered}).
\end{proof}

\begin{proof}[Proof of \cref{thm:additive}]
The upper bounds are \cref{lem:krr,lem:worst} together with $\mathcal O_2(K)\subset\mathcal U_2(K)$. We prove the two lower bounds in turn, then the stated asymptotics.

\emph{Pair-family lower bound, and its exactness.} For $a\ne b$ let $u_{ab}$ be the pair task $\pi=\frac12(\delta_a+\delta_b)$, $g=\delta_a-\delta_b$; it is single-crossing, so the bound applies to $\mathcal O_2(K)$. Here $h=\frac12(\delta_a-\delta_b)$ and $c=0$, so by \eqref{eq:patternmargin} a pattern pays iff it separates $a$ from $b$. Writing $m_{ab}=\sum_{S\ni a,\,S\not\ni b}\theta_S$ for the separation mass of a feasible $\theta$, and using $\VoI^*_{ab}=\frac{E-1}{2(1+E)}$ from \cref{lem:twoaction},
\[
v_{ab}(S)=\frac{E-1}2\,\mathbf 1[a\in S,\ b\notin S],
\qquad
\VoI_{ab}(\theta)=\frac{E-1}2\,m_{ab},
\qquad
\mathrm{gap}_{ab}(\theta)=\frac{E-1}2\Bigl[\frac1{1+E}-m_{ab}\Bigr].
\]
Each pattern $S$ separates exactly $|S|(K-|S|)$ ordered pairs, so by the cost identity of \cref{lem:feasible}
\[
\sum_{a\ne b}m_{ab}=\sum_S\theta_S\,|S|(K-|S|)
\ \le\ \max_S\frac{|S|(K-|S|)}{\cost(S)}\cdot\sum_S\theta_S\cost(S)
\ =\ K f_K(\eps).
\]
Among the $K(K-1)$ ordered pairs some $m_{ab}\le f_K(\eps)/(K-1)$, and that pair's gap is the stated lower bound. The bound is exact: let $j^*$ attain $f_K$ and put $\theta$ uniform on all $j^*$-subsets, scaled to be feasible (possible by symmetry, with no constant-pattern mass). Every $S$ in the support attains the maximum above, so $\sum_{a\ne b}m_{ab}=Kf_K(\eps)$ exactly, and by symmetry all $m_{ab}$ equal $f_K(\eps)/(K-1)$.

\emph{$\sqrt K$ lower bound.} Let $n=\lfloor K/2\rfloor$. For every $n$-subset $S^*$ let $u_{S^*}$ have uniform prior and gain $g=\mathbf 1_{S^*}-\mathbf 1_{(S^*)^c}$, so that $h=\pm1/K$, $c=(2n-K)/K$ and $h^+=n/K$. Then \cref{lem:twoaction} and $c\le0$ give, for every $S^*$ and every pattern $S$,
\begin{gather*}
\VoI^*_{u_{S^*}}=\frac12\tanh\frac\eps2-\frac{\mathbf 1[K\text{ odd}]}{2K},\\
v_{S^*}(S)\ \le\ \frac{E-1}K\,\bigl(2X-|S|\bigr)^+,
\qquad
X=|S\cap S^*| .
\end{gather*}
Now draw $S^*$ uniformly among $n$-subsets: $X$ is hypergeometric with
\[
\E\bigl[2X-|S|\bigr]=\frac{|S|(2n-K)}K\le0,
\qquad
\mathrm{Var}\,X\le\frac{|S|(K-|S|)}{4(K-1)}\le\frac{K^2}{16(K-1)} .
\]
For any $Y$ with $\E Y\le0$ we have $Y^+\le(Y-\E Y)^+$ pointwise, so $\E[Y^+]\le\E[(Y-\E Y)^+]\le\sqrt{\mathrm{Var}\,Y}$. Applied to $Y=2X-|S|$ this yields, for every n.p.\ $S$,
\[
\E_{S^*}\,v_{S^*}(S)\ \le\ \frac{E-1}K\cdot\frac K{2\sqrt{K-1}}\ =\ \frac{E-1}{2\sqrt{K-1}},
\]
and $0$ for constant $S$. Since $\sum_{S\,\mathrm{n.p.}}\theta_S\le K/(E+K-1)$ by the cost identity with $\cost(S)\ge E+K-1$ (\cref{lem:feasible}), averaging the gap over $S^*$ gives
\[
\max_{S^*}\,\mathrm{gap}_{S^*}(\theta)\ \ge\ \E_{S^*}\,\mathrm{gap}_{S^*}(\theta)\ \ge\ \VoI^*-\frac{(E-1)K}{2(E+K-1)\sqrt{K-1}} .
\]

\emph{Asymptotics and regime.} $f_2=1/(E+1)$ makes the pair bound $0$ at $K=2$, consistent with $A=0$ there. As $\eps\to0$, $f_K\to\lfloor K/2\rfloor\lceil K/2\rceil/K$, so the pair bound is
\[
\frac\eps4\Bigl(1-\frac{2\lfloor K/2\rfloor\lceil K/2\rceil}{K(K-1)}\Bigr)+O(\eps^2),
\]
which equals $\frac\eps8\frac{K-2}{K-1}$ for even $K$. Once $E\ge K$, $j=1$ attains $f_K$ and the pair bound equals $\frac{(E-1)(K-2)}{2(E+1)(E+K-1)}$, against the upper bound $\frac{K-1}{E+K-1}$. The $\sqrt K$ bound is positive iff
\[
\frac{(E-1)K}{(E+K-1)\sqrt{K-1}}\ <\ \tanh\frac\eps2-\frac{\mathbf 1[K\text{ odd}]}K ;
\]
for $K\ge E$ the left side is of order $(E-1)/\sqrt K$, so the bound is informative once $\sqrt K\gg(E-1)/\tanh(\eps/2)=E+1$, i.e.\ $K\gg e^{2\eps}$. Numerically it is positive at $(K,\eps)=(16,1)$ and $(64,2)$, and only beyond $K\approx3{,}000$ at $\eps=4$.
\end{proof}

\subsection{\Cref{prop:ledger}}

\begin{proof}
\emph{The decomposition.} By the chain rule for the observer's filtration and Bayes' rule,
\begin{gather*}
P(h\mid s,c)=\prod_{i=1}^nP(e_i\mid s,c,h_{<i}),\\
\log\frac{P(s\mid h,c)}{P(s'\mid h,c)}
=\log\frac{\pi(s\mid c)}{\pi(s'\mid c)}
+\sum_{i=1}^n\log\frac{P(e_i\mid s,c,h_{<i})}{P(e_i\mid s',c,h_{<i})},
\end{gather*}
where the factor of event $i$ is the law listed for its kind (rule, holder action, opponent action, release). Grouping the sum by event kind yields the ledger. The opponent's factors $\sigma_E(e_i\mid c,h_{<i})$ do not depend on $s$, so they coincide for $s$ and $s'$ and cancel. Each release factor is bounded in absolute value by $\eps_i(h_{<i})$ — this is precisely the LDP condition on $Q_i(\cdot\mid\cdot,h_{<i})$ — so the release account lies in $[-\sum_i\eps_i,\sum_i\eps_i]$ on every history.

\emph{An observer who does not know $c$.} Condition every law on the public past only. The opponent's actions are then correlated with $s$ through $c$, no longer cancel, and form a fifth account; the release account is unchanged because $Q_i$ depends on $(s,h_{<i})$ only.

\emph{Re-solved equilibrium.} If the holder's strategy conditions on $z$, the strategy account depends on $z$, but the decomposition and the bound on the release account are unchanged.
\end{proof}

\subsection{\Cref{thm:gain}}

\begin{lemma}
\label{lem:tv}
If $p,q\in\Delta_Z$ have $p\le Eq$ and $q\le Ep$ pointwise, then $\frac12\|p-q\|_1\le\tanh(\eps/2)$, with equality for binary randomised response.
\end{lemma}
\begin{proof}
Let $A=\sum_{z:p(z)>q(z)}p(z)$ and $B=\sum_{z:p(z)>q(z)}q(z)$, so that $\frac12\|p-q\|_1=A-B$. Summing the constraint $q\ge p/E$ over $\{p>q\}$ gives $B\ge A/E$; summing $p\ge q/E$ over the complement gives $1-A\ge(1-B)/E$, i.e.\ $B\ge1-E+EA$. Hence
\[
A-B\ \le\ \min\{A-A/E,\ A-1+E-EA\}\ =\ (E-1)\min\{A/E,\ 1-A\},
\]
a piecewise-linear function of $A$, largest where the two pieces meet, at $A=E/(1+E)$, with value $(E-1)/(1+E)=\tanh\frac\eps2$. (The constraints allow $A$ itself to exceed $E/(1+E)$ — e.g.\ $p=(0.8,0.2)$, $q=(0.6,0.4)$ at $E=2$ — only the difference $A-B$ is maximised there.) Binary randomised response attains equality, with $A=E/(1+E)$ and $B=1/(1+E)$.
\end{proof}

\begin{lemma}[symmetrisation]
\label{lem:sym}
$\sum_s\pi(s)(Q(z\mid s)-Q(z))f(s)=\sum_{s<s'}\pi(s)\pi(s')(Q(z\mid s)-Q(z\mid s'))(f(s)-f(s'))$, where $Q(z)=\sum_{s'}\pi(s')Q(z\mid s')$.
\end{lemma}
\begin{proof}
Substituting $Q(z)=\sum_{s'}\pi(s')Q(z\mid s')$ and $\sum_{s'}\pi(s')=1$, the left side equals
$\sum_{s,s'}\pi(s)\pi(s')(Q(z\mid s)-Q(z\mid s'))f(s)$. Exchanging the names of $s$ and $s'$ negates the middle factor, so averaging the two expressions replaces $f(s)$ by $\frac12(f(s)-f(s'))$; the diagonal vanishes, and collecting each unordered pair gives the claim.
\end{proof}

\begin{proof}[Proof of \cref{thm:gain}]
\emph{The one-shot bound.} Let $a_z$ be an optimal action given $z$. Since $\max_a\sum_s\pi(s)u(s,a)\ge\sum_s\pi(s)u(s,a_z)$ for every $z$ and $\sum_zQ(z)=1$,
\[
\VoI_u(Q)\ \le\ \sum_z\sum_s\pi(s)\bigl(Q(z\mid s)-Q(z)\bigr)u(s,a_z).
\]
Replacing $u(s,a)$ by $u(s,a)-\min_{a'}u(s,a')$ changes neither $a_z$ nor the right side, because $\sum_z(Q(z\mid s)-Q(z))=0$ for each $s$; so assume $0\le u(s,a)\le\Delta_s$. Applying \cref{lem:sym} with $f=u(\cdot,a_z)$ for each $z$, bounding $|f(s)-f(s')|\le\max(\Delta_s,\Delta_{s'})$, and summing over $z$ gives the first inequality,
\[
\VoI_u(Q)\ \le\ \sum_{s<s'}\pi(s)\pi(s')\max(\Delta_s,\Delta_{s'})\,\|Q_s-Q_{s'}\|_1 .
\]
\Cref{lem:tv} bounds each $\frac12\|Q_s-Q_{s'}\|_1$ by $\tanh\frac\eps2$, and $2\sum_{s<s'}\pi(s)\pi(s')=1-\sum_s\pi(s)^2$ gives the second. Equality: binary randomised response on the guess-the-state task has $\VoI=\frac E{1+E}-\frac12=\frac12\tanh\frac\eps2$.

\emph{Typed receivers.} Apply the bound conditionally on the receiver's type $c$ and average: $\sum_cP(c)\Delta_{u_c}\tanh\frac\eps2(1-\sum_s\pi(s\mid c)^2)$, valid because $Q$ does not depend on $c$.

\emph{Adaptive releases.} Suppose $Z_t\sim Q_t(\cdot\mid s,h_t)$, where each $Q_t(\cdot\mid\cdot,h_t)$ is $\eps_t(h_t)$-LDP and the budgets satisfy $\sum_t\eps_t(h_t)\le\eps$ along every history (the history may contain $z_{<t}$ and $s$-independent public events). Then the composite law $P(z_{1:T}\mid s)=\prod_tQ_t(z_t\mid s,h_t)$ has pairwise ratio at most $E$ across $s,s'$ — the per-factor ratios multiply — so the one-shot bound applies to the composite channel.

\emph{Interleaved $s$-dependent public events.} Let public events $r$ (rule events, or actions of a holder whose strategy does not condition on the releases) occur between releases with laws $P(r_i\mid s,h_{<i})$ that do not depend on earlier releases. Write $u_r(s,a)=\E[u\mid s,a,r]$ for the conditional payoff, $\Delta^*=\max_r\Delta_{u_r}$, and $\pi_r=P(\cdot\mid r)$ for the conditional prior. Conditionally on $r$ the prior is $\pi_r$, and $P(z_{1:T}\mid s,r)=\prod_tQ_t(z_t\mid s,h_t)$ has ratio at most $E$ because the laws of $r$ cancel from the likelihood ratio. Applying the one-shot bound conditionally on each $r$ and averaging, the gain of the releases over the public events alone is at most
\[
\E_r\Bigl[\Delta_{u_r}\tanh\frac\eps2\Bigl(1-\sum_s\pi_r(s)^2\Bigr)\Bigr]
\ \le\ \Delta^*\tanh\frac\eps2\Bigl(1-\sum_s\pi(s)^2\Bigr),
\]
the last step by Jensen's inequality, since $\pi_r\mapsto\sum_s\pi_r(s)^2$ is convex and $\E_r\pi_r=\pi$.

\emph{Evolving secret.} Suppose the transcript is $\eps$-LDP with respect to the whole path $s_{1:T}$, and let $f$ be any function of the path (for instance $f=s_t$). Then
\[
Q(z\mid f=v)=\sum_{\text{path}:\,f(\text{path})=v}P(\text{path}\mid f=v)\,Q(z\mid\text{path})
\]
is a mixture of channels whose pairwise ratios are at most $E$; a mixture of such channels again has ratio at most $E$ across the values $v$. Apply the one-shot bound to the channel on $f$ with the marginal prior of $f$.
\end{proof}

\begin{remark}
The two-release check in E2 (\texttt{krr2}: $\eps/2$ at the root and $\eps/2$ after each public card) used the unconditional range $\Delta_c$; the proposition covers it with the conditional $\Delta^*\ge\Delta_c$. Zero violations were observed with $\Delta_c$ in all $1{,}200$ cells, which is a check and not a consequence of the theorem. The gain of an opponent against a holder that re-solves its strategy with $Z$ is not covered by any statement above.
\end{remark}

\subsection{Numerical verification}
\label{app:checks}

Every statement is checked by exact computation in \texttt{scripts/check\_propositions.py}, and every check passes. For \cref{lem:feasible} the script checks the pattern-weight bound on LP optima (maximal excess $4\times10^{-16}$). \Cref{thm:all} is checked on random $2$--$4$-action tasks with $K\le6$, where the minimum ratio times $2^{K-1}-1$ is $1.000$, and on the near-threshold family, where $\rho^*\times N=1.000$. \Cref{thm:ordered} is checked on every E1 cell with ordered unit classes, and its guarantee also holds there for the three-action receivers it does not cover: the minimum ratio times $K-1$ is at least $1$ up to $5\times10^{-7}$. For \cref{thm:gain} the script covers the one-shot, pairwise and typed forms, the two-release form with a rule event (both the $\Delta^*$ and the conditional version) and the adaptive-budget form for evolving secrets, with zero violations over $1{,}360$ instances and maximal tightness $0.84$. For \cref{thm:pou}, the dual LP equals $\rho^*$ to $10^{-5}$ on $16$-task Hidden-Unit sets, every explicit certificate is at least $\rho^*$, and the exclusive-family bound equals $\rho^*$ exactly on six near-threshold families. For \cref{thm:additive}, the pair-family LP equals the closed form to $10^{-6}$ for $K\le8$, the half-set-family LP exceeds the $\sqrt K$ bound, the \kRR\ gap stays below $(K-1)/(E+K-1)$ (maximal ratio $0.41$), and the threshold mechanism's gap on $7{,}200$ random single-crossing tasks stays below its closed form (maximal ratio $0.80$), with equality on the pair task.

\section{Pre-registration, Correctness Audit and Additional Results}

\subsection{Pre-registration and multiple testing}
\label{app:prereg}

Hypotheses, thresholds, the $\eps$ grid, the effective-task rule ($\VoI^*_u(\eps)\ge10^{-3}\times$ the non-private value), the lexicographic tie-breaking of the LPs, the heterogeneity measures, the $60/20/20$ splits by receiver and the bootstrap settings were written down before the formal runs; the released repository contains the record, the SHA-256 of every configuration, code file and analysis output, and fingerprints of every split. The record is self-hosted; it was not lodged with a third-party registry, which we state as a limitation. Deviations from the record are listed with each experiment: in E1 the regression is cell-demeaned with a cluster bootstrap rather than a mixed-effects model, a third heterogeneity measure ($N$) was added at implementation time, and the class-level LP was added after the generalisation split was analysed; in E2 the attacker is exact Bayesian only and the multi-round bound is checked with two non-adaptive releases; in E3 the $K\ge3$ schedule uses a belief projection; in E4 the summary is fitted by coordinate ascent, the attacker is exact Bayesian, the B11 baseline is a stand-in, and the general-sum interpolation (\cref{app:e4nz}) was designed after the H4a verdict was known and is reported as exploratory with no multiplicity correction; in E5 no neural or foundation-model predictor was run.

The pre-registration listed four main hypotheses. One of them, H2, is an exact zero-violation check of a proved theorem, which is a certification rather than a sampled test, so \cref{tab:holm} reports it outside the Holm ordering and applies the Holm step-down to the three sampled hypotheses while keeping the thresholds of the pre-registered $m=4$ family ($\alpha/4,\alpha/3,\alpha/2$); this is the stricter of the two readings and gives the same verdicts as ordering all four.

\begin{table}[H]
\caption{Holm correction over the three sampled pre-registered main hypotheses, $\alpha=0.05$, thresholds of the pre-registered $m=4$ family. $p=10^{-4}$ is the bootstrap floor ($10{,}000$ resamples). H2 is an exact certification and is listed for completeness.}
\label{tab:holm}
\centering\footnotesize
\begin{tabular}{llcccl}
\toprule
Hyp. & Pre-registered test & one-sided $p$ & Holm threshold & adjusted $p$ & Verdict \\
\midrule
H1c & E1 worst-task ratio, ratio-LP $-$ B8 $>0.10$ (in-sample) & $1.0\times10^{-4}$ & $0.0125$ & $4.0\times10^{-4}$ & supported \\
H3b & E3 pooled relative gain of \textsc{UniPriv}-Seq $>10\%$ & $1.0\times10^{-4}$ & $0.0167$ & $4.0\times10^{-4}$ & supported \\
H4a & E4 hypervolume $>$ B8 and $>$ B11 & $0.94$ & $0.025$ & $1.0$ & not supported \\
\midrule
H2 & E2 gain bound, zero violations (exact, $9{,}573\times4$ cells) & --- & --- & --- & certified \\
\bottomrule
\end{tabular}
\end{table}

\subsection{E0: correctness and privacy audit}
\label{app:e0}

Every finite-output mechanism used in E1--E5 ($555$ channels over $K\in\{2,\dots,12\}$ and the $\eps$ grid, including the LP mechanisms on Hidden-Unit design cells and the plan-recommendation channel of E4) satisfies $\max_{z,s,s'}\log Q(z\mid s)/Q(z\mid s')\le\eps$ with maximal excess $1.7\times10^{-13}$ and column sums within $8.5\times10^{-14}$ of one. The only sampled implementation (the inversion sampler of randomised response in E3) was audited black-box: $10^6$ draws per secret for $K\in\{2,3,4,6\}$ and $\eps\in\{0.25,\dots,4\}$, Clopper--Pearson intervals \citep{clopper1934use} with Bonferroni correction over all (pair, output) comparisons; the certified lower bound on the realised $\eps$ never exceeded the nominal value (minimum slack $0.004$, resolution $0.015$). Two deliberately broken samplers, one using $1.25\eps$ and one whose flip can land on the true secret, are caught in every cell; a float32 rounding of the stay probability (deviation $\approx10^{-7}$) is below the audit's resolution, which documents that limit. Kuhn poker's value is $-1/18$ to $10^{-4}$.

\subsection{E1: heterogeneity regression}
\label{app:h1b}

\begin{table}[H]
\caption{H1b: cell-demeaned regression of PoU on each heterogeneity measure, controlling for $K$, the number of tasks and $\eps$; $6{,}600$ instance clusters, $197{,}417$ cells, cluster bootstrap. The pre-registered threshold is a partial $R^2$ of $0.2$. The two pre-registered measures are strongly correlated across cells and give almost identical coefficients; they are two readings of one heterogeneity signal, not two independent confirmations.}
\centering\footnotesize
\begin{tabular}{lcccc}
\toprule
Heterogeneity measure & $\beta$ per SD & 95\% CI & partial $R^2$ & 95\% CI \\
\midrule
Mean Jaccard distance of optimal bipartitions (pre-reg.) & 0.0623 & [0.0611, 0.0636] & 0.2129 & [0.2070, 0.2191] \\
Effective rank of gain vectors (pre-reg.) & 0.0624 & [0.0609, 0.0639] & 0.2132 & [0.2062, 0.2204] \\
Number of distinct optimal bipartitions $N$ (added later) & 0.0551 & [0.0536, 0.0565] & 0.1662 & [0.1612, 0.1713] \\
\bottomrule
\end{tabular}
\end{table}

\begin{figure}[H]
\centering
\begin{subfigure}[t]{0.4\textwidth}\includegraphics[width=\linewidth]{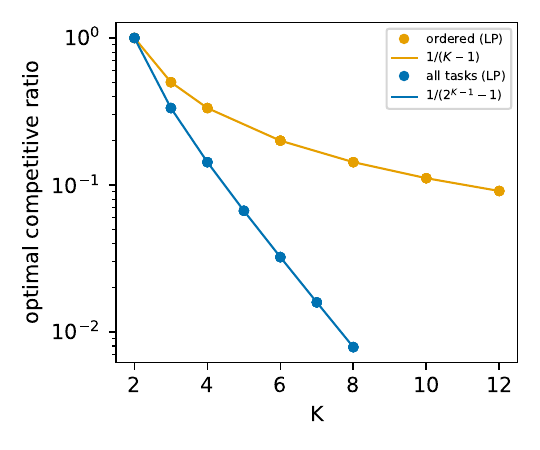}\caption{Theorem constants}\end{subfigure}\qquad
\begin{subfigure}[t]{0.4\textwidth}\includegraphics[width=\linewidth]{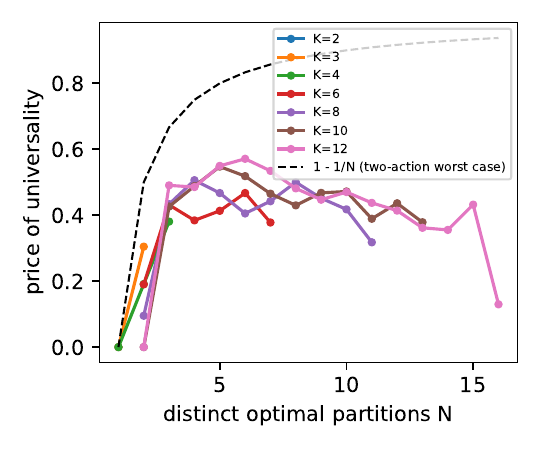}\caption{PoU vs.\ $N$}\end{subfigure}
\caption{E1. (a) Worst-task ratio of \UniPriv-ratio on the near-threshold families against $1/(2^{K-1}-1)$ and $1/(K-1)$. (b) PoU against the number of distinct optimal bipartitions $N$ within $(K,m,\eps)$ cells; \cref{thm:pou}(iii) gives the mechanism.}
\end{figure}

\subsection{E2: figures}
\label{app:e2fig}

\begin{figure}[H]
\centering
\begin{subfigure}[t]{0.24\textwidth}\includegraphics[width=\linewidth]{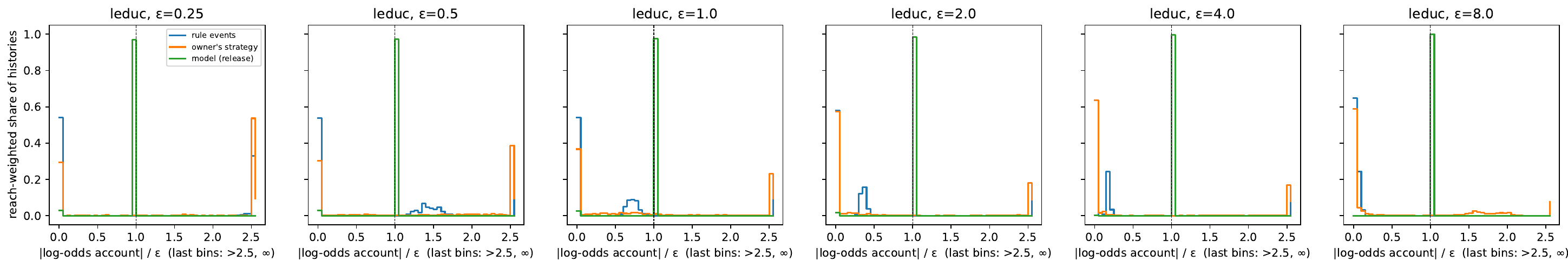}\caption{Three accounts}\end{subfigure}
\begin{subfigure}[t]{0.24\textwidth}\includegraphics[width=\linewidth]{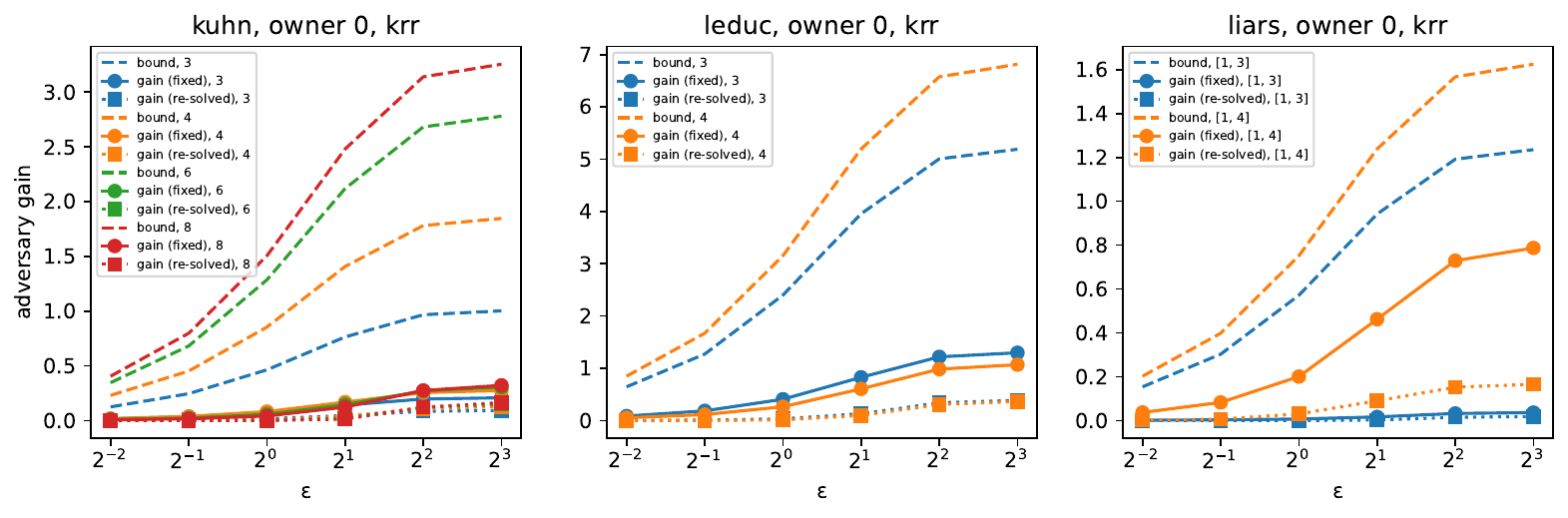}\caption{Opponent gain vs.\ bound}\end{subfigure}
\begin{subfigure}[t]{0.24\textwidth}\includegraphics[width=\linewidth]{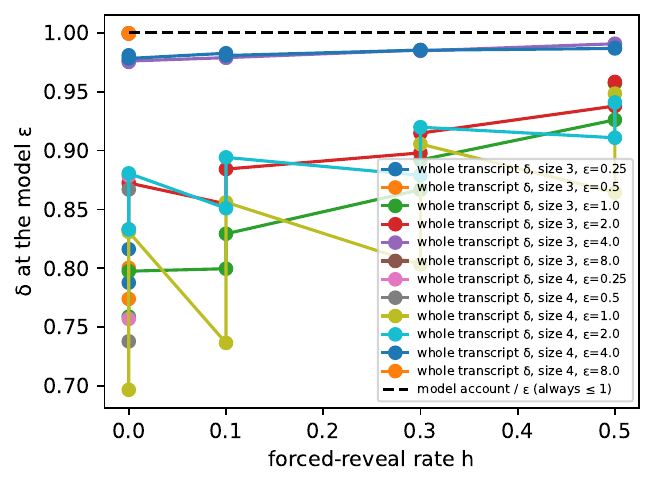}\caption{Forced reveals}\end{subfigure}
\begin{subfigure}[t]{0.24\textwidth}\includegraphics[width=\linewidth]{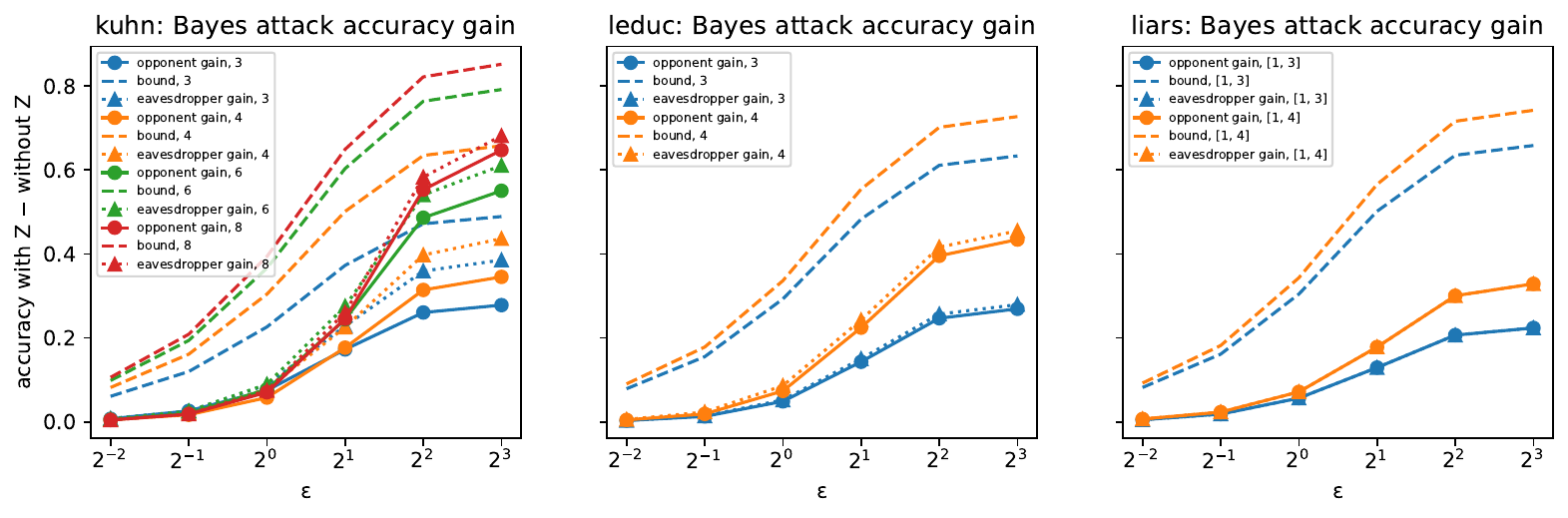}\caption{Attack advantage vs.\ bound}\end{subfigure}
\caption{E2. (a) Reach-weighted distribution of the rule, strategy and release accounts in units of $\eps$. (b) Fixed-strategy and re-solved opponent gain against the bound of \cref{thm:gain}. (c) Whole-transcript $\delta(\eps)$ against the forced-reveal rate $h$ in Leduc; the release account is $\eps$ throughout. (d) Bayes attacker advantage against the bound.}
\label{fig:e2}
\end{figure}

\subsection{E3: where the schedule gains}
\label{app:e3}

\begin{figure}[H]
\centering
\includegraphics[width=0.42\linewidth]{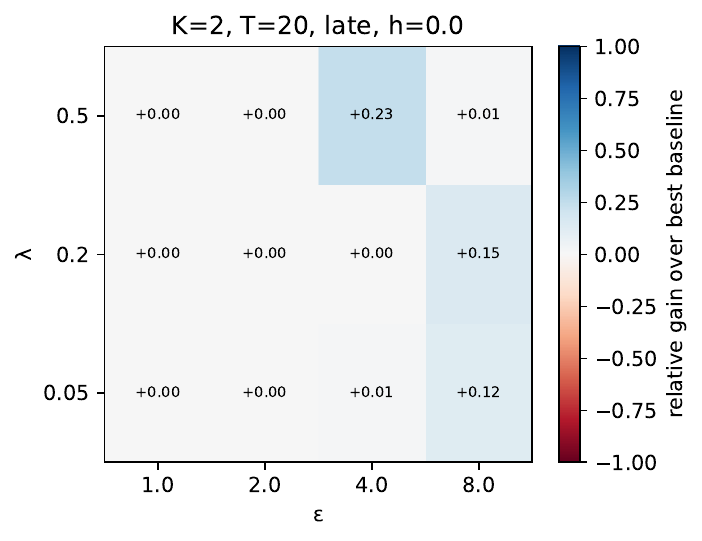}
\caption{E3: phase diagram of \UniPriv-Seq's relative gain over the strongest baseline; in the blank region ($h=0$, $T\le20$) betting on the first heavy round is already optimal.}
\label{fig:e3}
\end{figure}

\begin{figure}[H]
\centering
\includegraphics[width=0.4\linewidth]{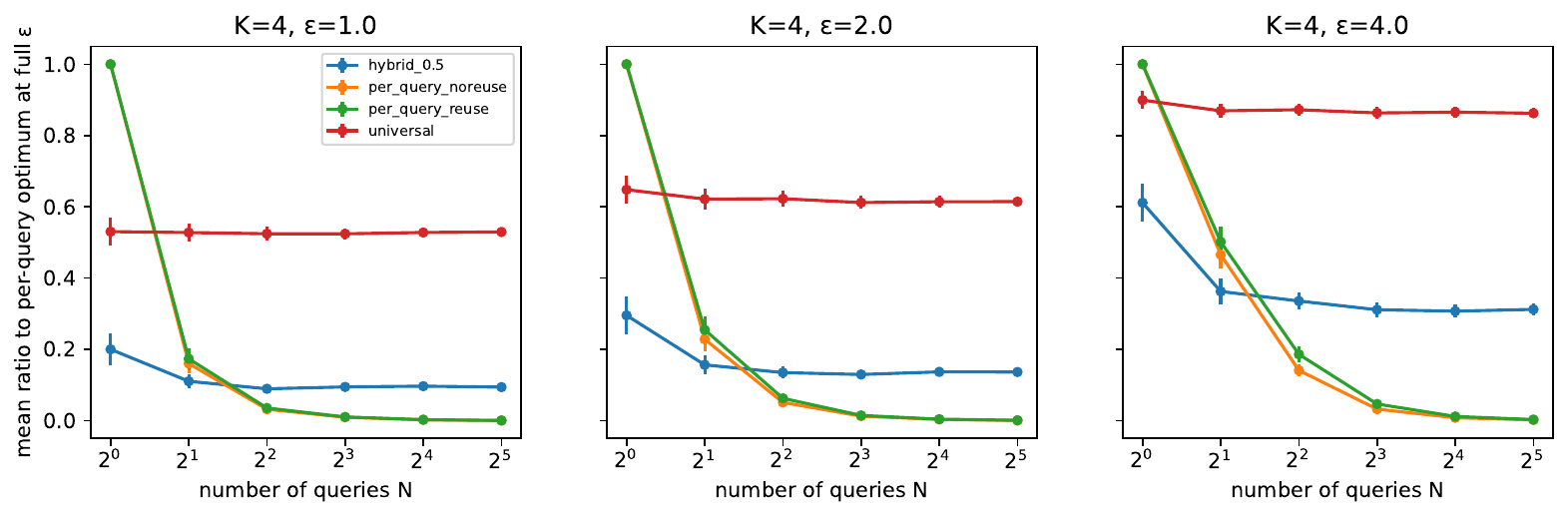}
\caption{E3: one universal release against per-query tailored releases with posterior reuse, relative to the per-query optimum with the full budget; the crossover is $N^*=2$.}
\end{figure}

\begin{table}[H]
\caption{H3b by factor, relative and absolute: fraction of cells whose relative-gain CI lower bound is $\ge10\%$, mean relative gain, fraction of cells whose absolute-gain CI lies above $0$, mean absolute gain in retained value and the mean retention of the strongest baseline $\to$ \UniPriv-Seq ($864$ cells with $\lambda>0$ and non-uniform importance; retention is $0$ for no release and $1$ for the full-information value; instance bootstrap, $10{,}000$ resamples).}
\centering\small
\begin{tabular}{llcccc c}
\toprule
Factor & Level & Rel.\ CI $\ge10\%$ & Mean rel.\ gain & Abs.\ CI $>0$ & Mean abs.\ gain & Retention best $\to$ Seq \\
\midrule
Forced-reveal rate $h$ & 0 & 25\% & +8\% & 62\% & +0.028 & $0.39\to0.42$ \\
 & 0.1 & 55\% & +19\% & 95\% & +0.046 & $0.32\to0.37$ \\
 & 0.3 & 72\% & +39\% & 91\% & +0.071 & $0.26\to0.33$ \\
Horizon $T$ & 10 & 24\% & +6\% & 81\% & +0.030 & $0.46\to0.49$ \\
 & 20 & 55\% & +17\% & 84\% & +0.052 & $0.33\to0.38$ \\
 & 50 & 72\% & +43\% & 83\% & +0.063 & $0.18\to0.24$ \\
Budget $\varepsilon$ & 1 & 31\% & +14\% & 65\% & +0.007 & $0.13\to0.13$ \\
 & 2 & 38\% & +14\% & 77\% & +0.018 & $0.26\to0.27$ \\
 & 4 & 56\% & +21\% & 90\% & +0.048 & $0.41\to0.46$ \\
 & 8 & 77\% & +39\% & 99\% & +0.120 & $0.50\to0.62$ \\
Mixing rate $\lambda$ & 0.05 & 33\% & +10\% & 72\% & +0.039 & $0.41\to0.44$ \\
 & 0.2 & 53\% & +26\% & 88\% & +0.055 & $0.31\to0.36$ \\
 & 0.5 & 66\% & +31\% & 89\% & +0.051 & $0.26\to0.31$ \\
$K$ & 2 & 54\% & +23\% & 89\% & +0.056 & $0.37\to0.42$ \\
 & 3 & 52\% & +22\% & 82\% & +0.050 & $0.33\to0.38$ \\
 & 4 & 50\% & +22\% & 80\% & +0.046 & $0.31\to0.36$ \\
 & 6 & 46\% & +21\% & 79\% & +0.042 & $0.28\to0.32$ \\
Importance & late & --- & --- & 73\% & +0.044 & $0.34\to0.38$ \\
 & random & --- & --- & 92\% & +0.053 & $0.31\to0.36$ \\
\midrule
All cells & & 50\% & +22\% & 83\% & +0.048 & $0.32\to0.37$ \\
\bottomrule
\end{tabular}
\end{table}

\subsection{E4: Fog-Hex}
\label{app:foghex}

\begin{table}[H]
\caption{E4: worst-context retention (mean retention in parentheses), learned summary, $L=8$, oracle-normalised, $10$ seeds; the upper block is in-sample, the lower block held-out. Best worst-context value in bold.}
\label{tab:e4}
\centering\footnotesize
\begin{tabular}{lrcccccc}
\toprule
Contexts & $\varepsilon$ & \textsc{UniPriv}-ratio & \textsc{UniPriv}-add & Average LP (B8) & $k$-RR & Threshold & Class \textsc{UniPriv}-ratio \\
\midrule
Design & 0.25 & \textbf{0.41 (0.48)} & 0.06 (0.49) & 0.01 (0.61) & 0.00 (0.26) & 0.06 (0.42) & 0.09 (0.44) \\
 & 1 & \textbf{0.31 (0.46)} & 0.01 (0.49) & 0.00 (0.56) & 0.00 (0.32) & 0.00 (0.38) & 0.00 (0.41) \\
 & 2 & \textbf{0.29 (0.48)} & 0.00 (0.54) & 0.00 (0.60) & 0.00 (0.47) & 0.00 (0.34) & 0.01 (0.45) \\
 & 4 & \textbf{0.50 (0.70)} & 0.10 (0.80) & 0.12 (0.85) & 0.09 (0.84) & 0.00 (0.32) & 0.06 (0.66) \\
 & 8 & \textbf{0.96 (0.98)} & 0.95 (0.99) & \textbf{0.95 (1.00)} & \textbf{0.95 (1.00)} & 0.00 (0.31) & 0.82 (0.91) \\
\midrule
Held-out types & 0.25 & 0.20 (0.44) & \textbf{0.27 (0.50)} & 0.02 (0.53) & 0.16 (0.26) & 0.18 (0.44) & 0.22 (0.45) \\
 & 1 & 0.04 (0.42) & 0.03 (0.48) & 0.00 (0.46) & 0.03 (0.31) & 0.05 (0.39) & \textbf{0.07 (0.42)} \\
 & 2 & 0.08 (0.48) & 0.10 (0.53) & 0.01 (0.57) & 0.04 (0.48) & 0.02 (0.37) & \textbf{0.11 (0.47)} \\
 & 4 & 0.14 (0.68) & 0.14 (0.80) & \textbf{0.17 (0.83)} & \textbf{0.17 (0.83)} & 0.02 (0.34) & 0.16 (0.68) \\
 & 8 & 0.91 (0.98) & \textbf{0.95 (0.99)} & \textbf{0.95 (1.00)} & \textbf{0.95 (1.00)} & 0.03 (0.34) & 0.82 (0.92) \\
\bottomrule
\end{tabular}
\end{table}

\begin{figure}[H]
\centering
\includegraphics[width=0.4\linewidth]{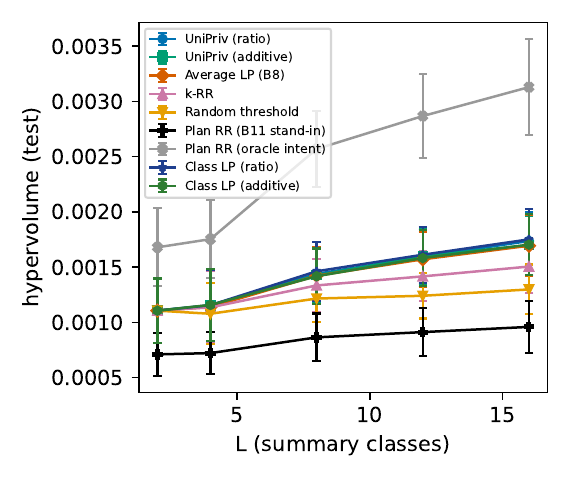}
\caption{E4: hypervolume against the summary size $L$; learned summaries dominate strength and random binning.}
\end{figure}

Hexagonal board of radius $2$ ($19$ cells, axial coordinates with $|q|,|r|,|q+r|\le2$), centre cell is the objective, $T=6$ turns. The holder $O$ has $m=4$ units with public starting positions (left column) and private types $s\in\{\text{scout},\text{infantry},\text{armour},\text{artillery}\}^4$, each type with attack $a$, defence $d$, move $v$ and range $g$; the prior is a product of per-context Dirichlet draws. The teammate $R$ has $2$ units and the opponent $E$ has $3$, with public types and positions drawn per context; $R$'s type combination ($10$ possibilities) is the receiver type used for the $6/2/2$ split. Each turn $R$, $O$, $E$ move according to a plan chosen once at the start ($R$: advance, hold centre, flank, withdraw, support; $E$: assault, guard objective, harass weak flank, focus strongest, reserve; $O$ follows a type script), then units within range fight with hit probability $\sigma(a(1+\text{terrain})-d)$. Team payoff: objective held $+1$, each enemy unit destroyed $+0.25$, each own unit lost $-0.25$; zero-sum. Payoff tensors $U_c[s,a_R,a_E]$ are Monte-Carlo estimates with $n_{\rm roll}=48$ rolls per cell (mean standard error $0.069$, reported per world); all mechanism comparisons in a world share the same tensor, so they are paired and the tensor noise does not enter the paired differences. Summaries $g:[256]\to[L]$: learned by coordinate ascent on the design contexts to maximise $R$'s value of information when the class is public, strength binning, random binning. Tasks are $u_c(\ell,a_R)=\E[U_c[s,a_R,\bar a_E(c)]\mid g(s)=\ell]$ with $\bar a_E$ the opponent's no-$Z$ equilibrium mixture. Evaluation solves the zero-sum matrix game exactly for every $z$. The intent oracle broadcasts $\argmax_a u_c(s,a)$ of the evaluated context through randomised response and is not deployable. Hypervolume is computed in the ($-$gain, benefit) plane with reference point (max gain over all mechanisms and $\eps$ in the cell, $0$), after taking the Pareto front over $\eps$.

\subsection{E4: the general-sum interpolation (exploratory)}
\label{app:e4nz}

Everything in this subsection was designed after the H4a verdict was known; it tests the mechanism offered as the explanation of that verdict and carries no confirmatory weight. With $U_c[s,a_R,a_E]$ the zero-sum team payoff tensor of a context and $C_c=-0.25\times(\text{units destroyed on both sides})$ a common-interest casualty-aversion term computed from the same Monte-Carlo rollout stream, the $\lambda$-game pays the teammate $u_R=(1-\lambda)U_c+\lambda C_c$ and the opponent $u_E=-(1-\lambda)U_c+\lambda C_c$; $\lambda=0$ is the original game, $\lambda=1$ pure common interest. At $\lambda=0$ the pipeline reproduces the frozen E4 numbers exactly (payoff tensors and no-$Z$ equilibria bitwise equal; all $1{,}260$ aggregated evaluation points equal to $10^{-16}$). For $\lambda>0$ the no-release game and the re-solved game after each output $z$ are $5\times5$ bimatrix games; all Nash equilibria are found by exact support enumeration (at most $11$ per game, no degeneracies encountered) and the equilibrium worst for the team is reported, with the team-best one as a sensitivity column: their mean value gap grows to $0.04$ at $\lambda=1$ and no trend in \cref{tab:e4nz} changes direction under the optimistic selection. The run uses the learned summary at $L=8$, the full $\eps$ grid and the same $10$ seeds, $120$ contexts and splits as E4; summaries, tasks and channels are re-solved within each $\lambda$-environment, and $V_R$ keeps the E4 convention (the opponent plays its no-$Z$ equilibrium strategy, the teammate best-responds to each $z$).

\begin{table}[H]
\caption{The general-sum interpolation on the design contexts, $10$ seeds (mean $\pm$ s.e.). Line fit: per-seed OLS of teammate benefit on opponent gain over the $36$ (mechanism, $\eps$) points. The row $\lambda=0$ reproduces E4 at $L=8$, whereas \cref{sec:e4} pools the H4a hypervolumes over all $L$, hence its slightly narrower CI. Net value: best over deployable (mechanism, $\eps$) pairs, team-worst equilibrium; in parentheses the fraction of seeds where it is positive. Hypervolume differences are paired within seed, $\times10^{-5}$, bootstrap $95\%$ CIs; plan rec.\ is B11's stand-in.}
\label{tab:e4nz}
\centering\footnotesize
\begin{tabular}{lccccc}
\toprule
$\lambda$ & Line $R^2$ & Line slope & Best net value & HV: add $-$ avg.\ LP & HV: add $-$ plan rec. \\
\midrule
0 (zero-sum) & $0.999\pm0.000$ & $+0.76\pm0.02$ & $+0.0004$ (7/10) & $-1.2$ $[-3.7,1.3]$ & $+50$ $[36,65]$ \\
0.25 & $0.986\pm0.002$ & $+0.86\pm0.05$ & $+0.0043$ (9/10) & $-3.0$ $[-4.8,-1.5]$ & $+26$ $[19,35]$ \\
0.5 & $0.935\pm0.020$ & $+0.73\pm0.07$ & $+0.0068$ (10/10) & $-1.8$ $[-3.1,-0.5]$ & $+2.9$ $[-4.4,10]$ \\
0.75 & $0.536\pm0.096$ & $+0.36\pm0.42$ & $+0.0124$ (10/10) & $-0.3$ $[-1.3,0.7]$ & $+4.0$ $[0.3,8.0]$ \\
1 (common interest) & $0.395\pm0.089$ & $-0.34\pm0.30$ & $+0.0181$ (10/10) & $-0.2$ $[-0.6,0.2]$ & $+6.8$ $[2.2,12]$ \\
\bottomrule
\end{tabular}
\end{table}

\begin{figure}[H]
\centering
\includegraphics[width=\linewidth]{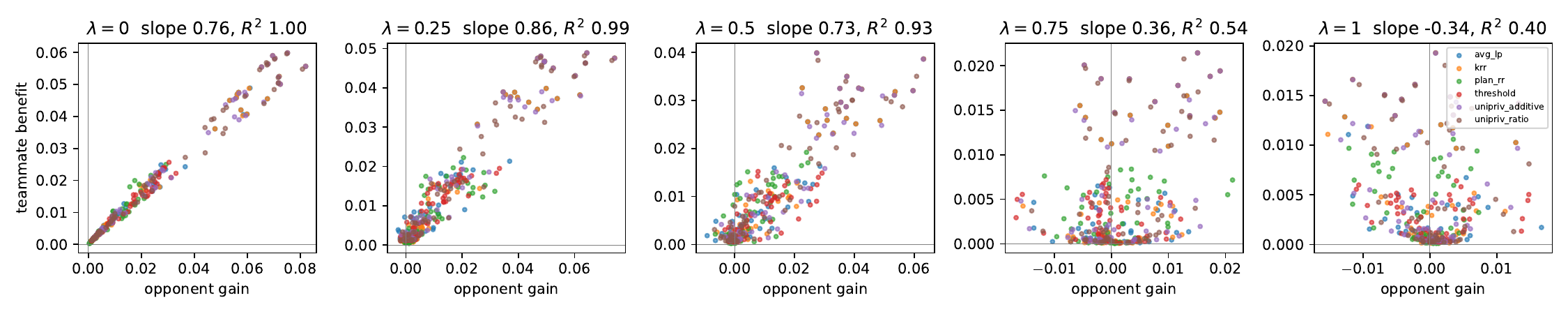}
\caption{Benefit against opponent gain on the design contexts, one panel per $\lambda$ (all deployable mechanisms and $\eps$, $10$ seeds pooled). At $\lambda=0$ every point lies on one line through the origin; by $\lambda=1$ the line is gone and points with negative gain appear: an opponent that hears $Z$ coordinates rather than exploits.}
\label{fig:e4nz_line}
\end{figure}

\begin{figure}[H]
\centering
\includegraphics[width=0.95\linewidth]{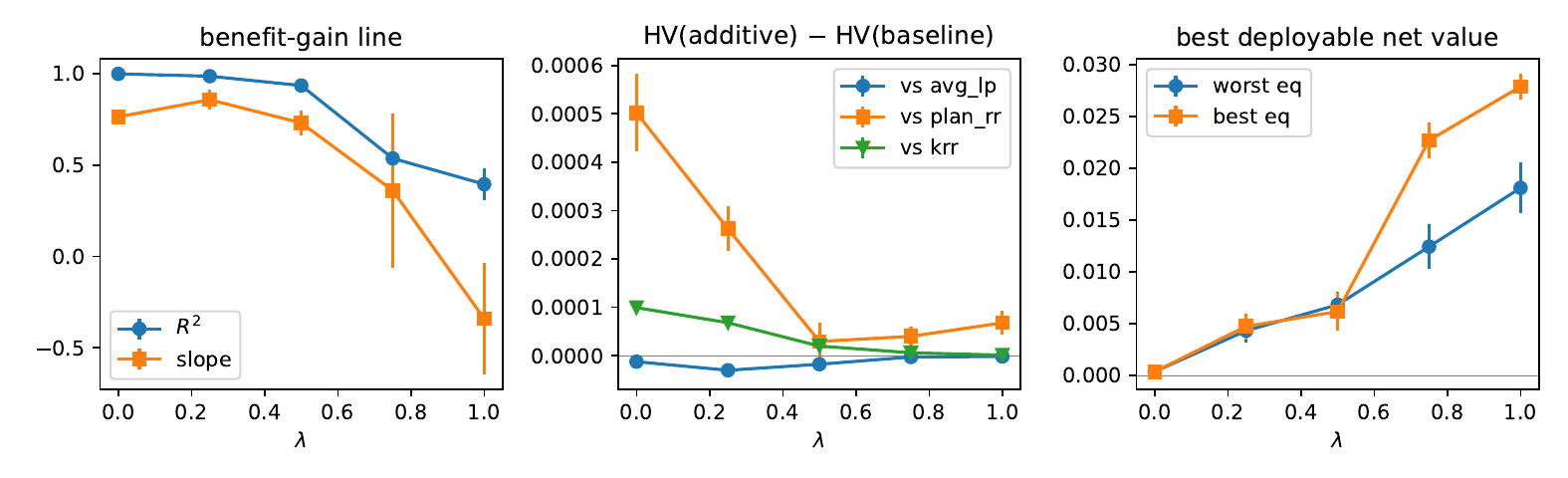}
\caption{Trends over $\lambda$: the line fit ($R^2$ and slope), the paired hypervolume differences of \UniPriv-add against the average LP, the plan recommendation and \kRR, and the best deployable net value under the team-worst and team-best equilibrium selections.}
\label{fig:e4nz_trends}
\end{figure}

\emph{Reading.} The two environmental predictions hold monotonically: the benefit--gain line dissolves and the best deployable net value turns positive in every seed from $\lambda=\tfrac12$ on, so the zero-sum payoff is what made every E4 release self-defeating and its Pareto geometry degenerate. The H4a statistic, however, never changes sign: \UniPriv-add and the average LP remain statistically indistinguishable on hypervolume at every $\lambda$ (the worst-context view shows no stable advantage either), consistent with E1's finding that the in-sample worst-receiver advantage was overfitting to the sampled contexts. The interpolation therefore separates the two readings of H4a's failure: the negative net value was environmental; the tie between the worst-case and average objectives is a property of the receiver population and survives in every mixture.

\subsection{E5--E7: tables}
\label{app:e5}

\begin{table}[H]
\caption{E5: Kendall $\tau$ of the mechanism ranking under each receiver belief / reading against the exact Bayesian receiver, by mean and by worst-task incremental ratio (all $\eps$ pooled).}
\centering\small
\begin{tabular}{llccc}
\toprule
Receiver belief & Reading & $\tau$, mean ratio & $\tau$, worst-task ratio & $\tau$, worst-task, $\varepsilon\ge4$ \\
\midrule
exact & literal & 0.50 & 0.43 & 0.60 \\
exact & recal & 0.99 & 0.64 & 1.00 \\
sample 10 & bayes & 0.92 & 0.42 & 0.83 \\
sample 10 & recal & 0.98 & 0.27 & 0.70 \\
sample 100 & bayes & 0.97 & 0.43 & 0.93 \\
sample 100 & recal & 0.94 & 0.42 & 0.93 \\
sample 1000 & bayes & 0.99 & 0.57 & 1.00 \\
sample 1000 & recal & 0.98 & 0.57 & 1.00 \\
temp 0.5 & bayes & 0.94 & 0.58 & 0.93 \\
temp 0.5 & recal & 0.94 & 0.46 & 0.97 \\
temp 2 & bayes & 0.93 & 0.40 & 0.90 \\
temp 2 & recal & 0.93 & 0.42 & 0.90 \\
\bottomrule
\end{tabular}
\end{table}

\end{document}